\documentclass[aps,prl,twocolumn,superscriptaddress,longbibliography,amsmath,amssymb,floatfix]{revtex4-2}

\usepackage{graphicx}
\usepackage{bm}
\usepackage{upgreek}
\usepackage{mathrsfs}
\usepackage[dvipsnames]{xcolor}
\usepackage{float}
\usepackage[hidelinks]{hyperref}

\newcommand{\sgn}{\operatorname{sgn}}

\begin{document}

\title{Fractional Fermi Seas in the One-Dimensional Yang--Gaudin Fermi Gas via Interaction Cycles}

\author{Xiangguo Yin}
\email{yinxiangguo@sxu.edu.cn}
\affiliation{Institute of Theoretical Physics and State Key Laboratory of Quantum Optics and Quantum Optics Devices, Shanxi University, Taiyuan 030006, China}
\affiliation{Collaborative Innovation Center of Extreme Optics, Shanxi University, Taiyuan 030006, China}

\author{Dawei Niu}
\affiliation{Institute of Theoretical Physics and State Key Laboratory of Quantum Optics and Quantum Optics Devices, Shanxi University, Taiyuan 030006, China}

\author{Jing Zhang}
\affiliation{Institute of Theoretical Physics and State Key Laboratory of Quantum Optics and Quantum Optics Devices, Shanxi University, Taiyuan 030006, China}

\author{Lingli Ye}
\affiliation{Institute of Theoretical Physics and State Key Laboratory of Quantum Optics and Quantum Optics Devices, Shanxi University, Taiyuan 030006, China}

\author{Yunbo Zhang}
\email{ybzhang@zstu.edu.cn}
\affiliation{Zhejiang Key Laboratory of Quantum State Control and Optical Field Manipulation, Department of Physics, Zhejiang Sci-Tech University, Hangzhou 310018, China}

\begin{abstract}
We study adiabatic interaction cycles in a one-dimensional two-component Yang--Gaudin Fermi gas. Using discrete and thermodynamic Bethe ansatz methods, we show that cyclic driving produces highly excited eigenstates with regular hole-block structures in the discrete charge quantum numbers, while spin quantum numbers remain consecutively occupied and hole-free. In the thermodynamic limit, this discrete pattern yields a two-plateau charge occupation: an inner fractional plateau scaling inversely with the cycle index and a fully occupied outer region, forming a fractional Fermi sea for spinful fermions. The zero-coupling momentum distribution exhibits sharp fractional plateaus that contrast with thermally broadened equilibrium distributions. This work identifies the Yang--Gaudin gas as a platform for fractional Fermi seas and provides experimentally observable signatures for cold-atom detection.
\end{abstract}

\maketitle

%=================== Main text ===================
\section{Introduction}
\label{sec:intro}

Ultracold atomic platforms provide exceptional control over quantum many-body dynamics~\cite{Bloch2008}. One-dimensional (1D) cold-atom gases are readily accessible in laboratory experiments, with interatomic interactions tunable via magnetic Feshbach resonances~\cite{Olshanii1998,Inouye1998,Chin2010}. A particularly intriguing phenomenon in these isolated quantum systems is the emergence of fractional Fermi seas (FFS)---highly excited eigenstates that exhibit uniform fractional occupancy over a finite Fermi volume. Unlike conventional thermal states, FFS are stabilized by integrability and described within the generalized Gibbs ensemble (GGE) framework~\cite{Rigol2007,Langen2015,Vidmar2016,Gamayun2020}. Recent breakthroughs have demonstrated that FFS can be generated in single-component 1D Bose gases through adiabatic interaction cycles~\cite{Bastianello2026,Zeng2026}, including the transition from the Tonks--Girardeau (TG)~\cite{Kinoshita2004,Haller2009} to super-Tonks--Girardeau (STG) regimes~\cite{Haller2009,Chen2010}. This cyclic protocol establishes a powerful paradigm for engineering non-thermal quantum states. However, whether such cycle-induced fractionalization can survive in \textit{multicomponent} quantum gases, where additional internal degrees of freedom and complex spin-charge coupling come into play~\cite{Senaratne2022}, remains largely unexplored.

As a paradigmatic representative of such multicomponent quantum gases, the two-component Yang--Gaudin model describes 1D spin-$1/2$ fermions with contact interactions and admits an exact solution via the nested Bethe ansatz (BA)~\cite{Yang1967,Gaudin1967}. Its equilibrium properties~\cite{Takahashi2005,Guan2013,Guan2022,Yin2024,Yin2026b} and non-equilibrium dynamics governed by thermodynamic Bethe ansatz (TBA) and generalized hydrodynamics (GHD)~\cite{Bertini2016,CastroAlvaredo2016,DeNardis2018,Doyon2020,Scopa2021,Scopa2022,Yin2026,Liu2026} have been extensively investigated. Crucially, the nested BA introduces additional spin rapidities, which dictate a highly non-trivial interplay between the charge and spin sectors. This motivates our central questions: When the system is subjected to repeated interaction cycles, how does the fractional occupancy develop in such a nested structure? Does the spin sector participate in this fractionalization, or does it remain inert? And how do the spin-resolved momentum distributions and one-body reduced density matrix (OBDM) evolve?

Here, we address these questions within the BA framework. Exploiting the continuity of charge quasimomenta and spin rapidities, we derive the exact evolution rules for the quantum numbers, which govern the occupation behavior in the thermodynamic limit. We demonstrate that the adiabatic cycles induce a pure charge-sector fractionalization: the charge quasimomenta develop regular hole blocks, resulting in a fractional occupation that decreases inversely with the cycle index, whereas the spin sector remains rigidly hole-free. We systematically study the evolution of quasimomenta, root densities, spin-resolved momentum distributions, and the OBDMs during the adiabatic evolution of the interaction. The predicted sharp fractional plateaus and the corresponding spatial correlations are amenable to experimental detection via time-of-flight measurements in ultracold-atom systems~\cite{Kinoshita2006}.

\section{Model and Interaction Cycles}
\label{sec:model}

We consider a 1D two-component Fermi gas with contact interactions confined to a ring of length $L$, consisting of $N$ particles, among which $M$ are spin-down fermions ($M \leq N/2$). The system is described by the Yang--Gaudin Hamiltonian
\begin{equation}
H = -\frac{\hbar^2}{2m} \sum_{j=1}^N \frac{\partial^2}{\partial x_j^2} + 2c \sum_{i<j} \delta(x_i - x_j),
\label{eq:hamiltonian}
\end{equation}
where $\hbar$ is the reduced Planck constant, $m$ is the fermion mass, $x_j$ denotes the position of the $j$-th fermion, and the contact term accounts for interactions between particles of opposite spin. We define the linear particle density $n = N/L$, the dimensionless interaction strength $\gamma = c/n$, and the polarization $P=(N-2M)/N$. Throughout this work, we set $\hbar = 2m = 1$.

\begin{figure*}[t]
\centering
\includegraphics[width=\textwidth,keepaspectratio]{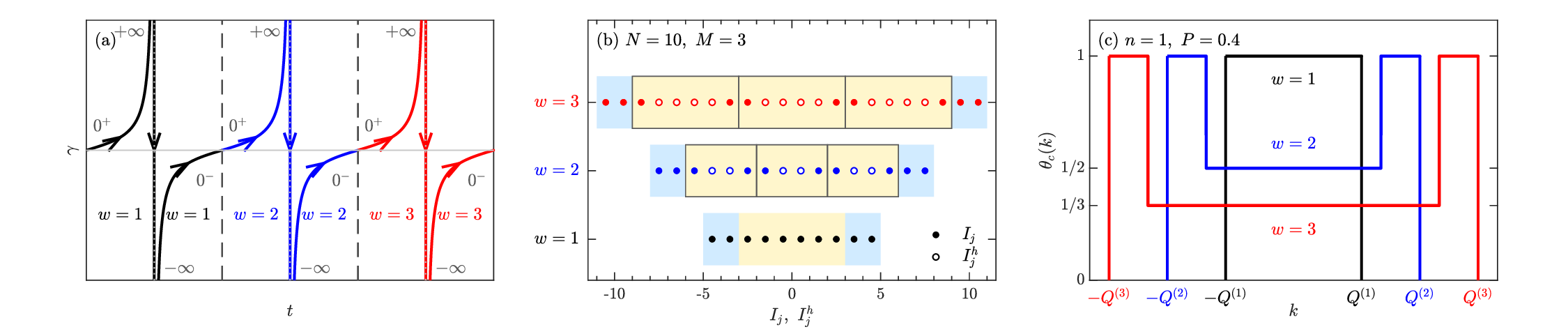}
\caption{Interaction cycles (a), charge quantum numbers (b), and charge occupation numbers (c). Black, blue, and red correspond to $w=1$, $2$, and $3$ throughout all panels. Panel (a) sketches the periodic interaction cycle $\mathcal{C}:0^{+}\to+\infty\to-\infty\to0^{-}\to0^{+}$ for $\gamma(t)$ versus time $t$. Vertical dashed lines separate successive cycles, dotted lines mark the rapid sweep from $+\infty$ to $-\infty$, and arrows indicate the evolution direction. Panel (b) shows occupied charge quantum numbers $I_j$ (solid circles) and unoccupied hole quantum numbers $I_j^h$ (open circles) for $N=10$, $M=3$. The yellow and blue shaded regions represent the inner and outer regions, respectively. Panel (c) displays the occupation numbers $\theta_c(k)$ for $n=1$, $P=0.4$, featuring the fractional plateau $\theta_c=1/w$ in the inner region and $\theta_c=1$ in the outer region.}
\label{fig:occupation}
\end{figure*}

The core of our protocol is a periodic interaction cycle $\mathcal{C}$, defined as
\begin{equation}
\mathcal{C}: \quad 0^+ \to +\infty \to -\infty \to 0^- \to 0^+,
\label{eq:cycle_path}
\end{equation}
whose evolution is illustrated in Fig.~\ref{fig:occupation}(a).
From the noninteracting ground state at \(\gamma=0^+\), we first adiabatically ramp the repulsive interaction to \(\gamma\to+\infty\), reaching the Fermi Tonks--Girardeau (FTG) state~\cite{Guan2013}. We then switch the interaction from strong repulsion to strong attraction, \(\gamma\to-\infty\), transferring the system to the Fermi super-Tonks--Girardeau (FSTG) state~\cite{Chen2010}. Theoretically, in this integrable system the strongly repulsive and strongly attractive limits describe the same quantum state; experimentally, this is realized by continuously sweeping the magnetic field across the Feshbach resonance~\cite{Zeng2026}. We next adiabatically ramp the interaction back through zero to \(\gamma=0^-\), and then cross the zero-coupling point to \(\gamma=0^+\), completing one cycle \(\mathcal{C}\). Repeating this cycle recursively generates a hierarchy of highly excited eigenstates. We label the cycle index by $w$, where $w=1$ corresponds to the initial ground state before any cycle is completed, and the index increments by unity after each completed cycle.

\section{Methods: BA and TBA}
\label{sec:methods}

The Hamiltonian [Eq.~\eqref{eq:hamiltonian}] admits exact solutions via the nested BA. Under periodic boundary conditions, eigenstates are labeled by $N$ charge quasimomenta $k_j$ and $M$ spin rapidities $\lambda_\alpha$. For the adiabatic cycles considered here, these variables remain real for both repulsive and attractive interactions and satisfy the discrete BA equations~\cite{Yang1967,Gaudin1967}
\begin{equation}
\begin{aligned}
k_j L &= 2\pi I_j - 2\sum_{\alpha=1}^{M} \arctan\frac{k_j - \lambda_\alpha}{c'}, \\
\sum_{j=1}^{N}\arctan\frac{\lambda_\alpha - k_j}{c'} &= \pi J_\alpha + \sum_{\beta=1}^{M}\arctan\frac{\lambda_\alpha - \lambda_\beta}{c},
\end{aligned}
\label{eq:BA}
\end{equation}
with $c'=c/2$, $j=1,2,\dots,N$ and $\alpha=1,2,\dots,M$. The ground state corresponds to charge quantum numbers $I_j=(N+1)/2-j$ and spin quantum numbers $J_\alpha=(M+1)/2-\alpha$. Quasimomenta (rapidities) are in one-to-one correspondence with the quantum numbers $I_j$ ($J_\alpha$). The energy and total momentum read $E=\sum_j k_j^2$ and $K=\sum_j k_j$, with $K=0$ for all adiabatic states in our protocol. For convenience, we restrict our discussion of finite systems to the case of even $N$ and odd $M$.

In the thermodynamic limit $L,N,M\to\infty$ at fixed densities $n=N/L$, $n_\uparrow=(N-M)/L$ and $n_\downarrow=M/L$, the discrete BA equations reduce to TBA integral equations. The system is described by charge and spin root densities $\rho_c(k)$ and $\rho_s(\lambda)$, with charge boundary $Q$ and spin boundary $B$, subject to $\int_{-Q}^{Q}\rho_c(k)\mathrm{d}k=n$ and $\int_{-B}^{B}\rho_s(\lambda)\mathrm{d}\lambda=n_\downarrow$. The total energy is $E=L\int_{-Q}^{Q}k^2\rho_c(k)\mathrm{d}k$. We further define total root densities $\rho_c^{\text{tot}}(k)$, $\rho_s^{\text{tot}}(\lambda)$ and hole densities $\rho_c^h(k)$, $\rho_s^h(\lambda)$ obeying $\rho_c^{\text{tot}}=\rho_c+\rho_c^h$ and $\rho_s^{\text{tot}}=\rho_s+\rho_s^h$. The TBA equations for the total root densities read
\begin{equation}
\begin{aligned}
\rho_c^{\text{tot}}(k) &= \frac{1}{2\pi}+\int_{-B}^{B}\mathrm{d}\lambda\,a_1(k-\lambda)\rho_s(\lambda), \\
s\rho_s^{\text{tot}}(\lambda) &= \int_{-Q}^{Q}\mathrm{d}k\,a_1(\lambda-k)\rho_c(k) \\
&\quad -\int_{-B}^{B}\mathrm{d}\lambda'\,a_2(\lambda-\lambda')\rho_s(\lambda'),
\end{aligned}
\label{eq:TBA}
\end{equation}
where $a_n(x)=\frac{1}{\pi}\frac{2nc}{n^2c^2+4x^2}$. The sign factor $s=\sgn(c)$ distinguishes the relative ordering of spin rapidities $\lambda_\alpha$ and their quantum numbers $J_\alpha$: $s=+1$ for repulsive interactions ($c>0$), where they follow the same ordering, whereas $s=-1$ in the attractive regime ($c<0$), where their order is reversed.

\section{Quantum Numbers and Fractional Occupation Numbers}
\label{sec:quantum}

Across the zero-coupling connection from $0^-$ to $0^+$, the scattering phases in Eq.~\eqref{eq:BA} flip sign and induce cycle-dependent quantum-number relabeling: $I_j^{(w+1)} = I_j^{(w)} + F_j$ and $J_\alpha^{(w+1)} = -J_\alpha^{(w)}$, where $F_j=\sum_{\alpha=1}^M \sgn(k_j-\lambda_\alpha)$. Iteration yields $J_\alpha^{(w)}=(-1)^{w-1}J_\alpha^{(1)}$. Consequently, the spin sector stays hole-free for all adiabatic cycles and maintains a Fermi-sea distribution, giving $\rho_s^\text{tot}=\rho_s$ in the thermodynamic limit.

The index-dependent shift $F_j$ generates regular hole blocks in the charge quantum numbers, indicated by open circles in Fig.~\ref{fig:occupation}(b). The set of unoccupied charge quantum numbers for these hole blocks reads
\begin{equation}
\mathcal{U}^{(w)}
=
\bigcup_{q\in\{J_\alpha^{(1)}\}}
\left\{
2wq+l:
l=-w+\frac{3}{2},\dots,w-\frac{3}{2}
\right\},
\end{equation}
while the occupied charge quantum numbers are given by $\{I_j^{(w)}\}=\{-I^{(w)},-I^{(w)}+1,\dots,I^{(w)}\}\setminus\mathcal{U}^{(w)}$ with the boundary $I^{(w)}=(N-1)/2+(w-1)M$. For $w=1$, $\mathcal{U}^{(1)}=\emptyset$, recovering the initial hole-free Fermi sea.

As shown in Fig.~\ref{fig:occupation}(b), this charge quantum-number space is divided into inner and outer regions. The inner region (yellow shade) consists of $M$ periodic units (black boxes), each containing $2w$ quantum slots. In every unit, only two slots are occupied (solid circles) and the remaining $2(w-1)$ slots are vacant (open circles), leading to a fractional average occupation $\theta_c=2/(2w)=1/w$. This flat plateau is visible in Fig.~\ref{fig:occupation}(c), where the occupation number $\theta_c(k)\equiv \rho_c(k)/\rho_c^\text{tot}(k)$ is defined as the ratio of the charge root density to the total root density in the thermodynamic limit. Such a plateau manifests the FFS embedded in the occupation numbers. Since there are $2M$ occupied quantum numbers within the inner region, the inner boundary $Q_h$ is fixed by $\int_{-Q_h}^{Q_h}\rho_c\,\mathrm{d}k=2n_\downarrow$. The outer region (blue shade in Fig.~\ref{fig:occupation}(b)) is hole-free, with all quantum slots consecutively filled, and its occupation probability saturates at $\theta_c=1$, matching the outer flat step in Fig.~\ref{fig:occupation}(c). The resulting charge occupation therefore forms a two-plateau structure.

\begin{figure*}[t]
\centering
\includegraphics[width=\textwidth,keepaspectratio]{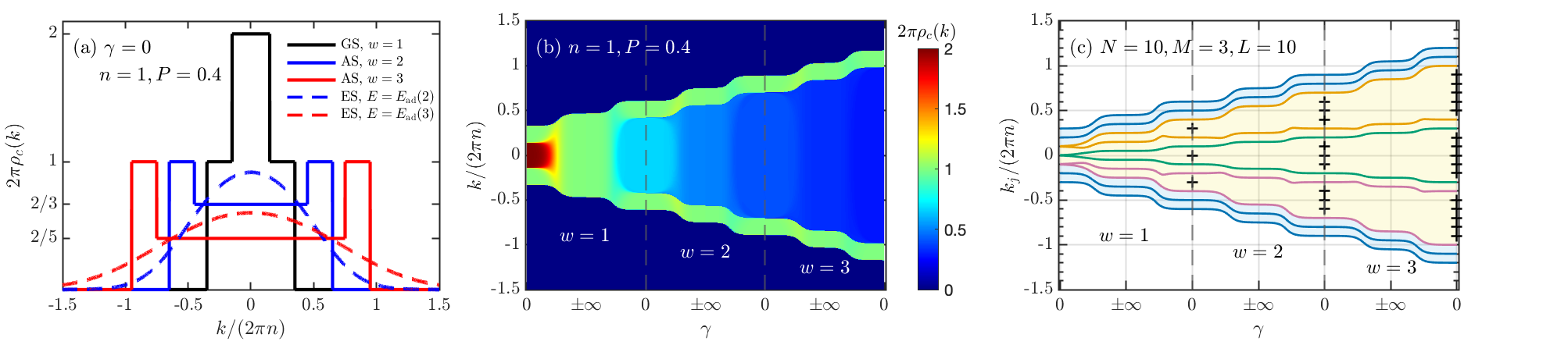}
\caption{Charge root density (a-b) and quasimomentum trajectories (c) over the first three interaction cycles. Panel (a) shows $2\pi\rho_c(k)$ at $\gamma=0$ in the thermodynamic limit for $n=1$, $P=0.4$, where GS, AS, and ES denote the ground state, adiabatic state, and equilibrium state, respectively. Panel (b) presents $2\pi\rho_c(k)$ on the $(\gamma,k/(2\pi n))$ plane for $n=1$, $P=0.4$, computed numerically from the TBA Eqs.~\eqref{eq:TBA}. Panel (c) displays dimensionless quasimomenta $k_j/(2\pi n)$ for $N=10$, $M=3$, $L=10$, obtained numerically from the BA Eqs.~\eqref{eq:BA}. The inner and outer regions are shaded yellow and blue, respectively. Black crosses ($+$) mark holes inside the inner region at $\gamma=0$. Gray vertical dashed lines separate adjacent cycles.}
\label{fig:k_rho}
\end{figure*}

\section{Root Density}
\label{sec:rootdensity}

At $\gamma=0$, the system wave function is built from single-particle plane waves, such that the momentum distribution coincides with the quasimomentum distribution and equals the charge root density in the thermodynamic limit. Solving the TBA Eqs.~\eqref{eq:TBA} with the above quantum numbers in the limit $c\to0^+$ yields the piecewise-constant charge root density
\begin{equation}
\rho_{c,+}^{(w)}(k)=
\begin{cases}
\dfrac{1}{(2w-1)\pi}, & |k|\leq Q_{h,+}^{(w)},\\[4pt]
\dfrac{1}{2\pi}, & Q_{h,+}^{(w)}<|k|\leq Q_{+}^{(w)},
\end{cases}
\end{equation}
alongside the spin root density
\begin{equation}
\rho_{s,+}^{(w)}(\lambda)=\frac{1}{2(2w-1)\pi},\quad |\lambda|\leq B_{+}^{(w)},
\end{equation}
where the boundaries satisfy $Q_{h,+}^{(w)}=B_{+}^{(w)}=(2w-1)\pi n_\downarrow$ and $Q_{+}^{(w)}=\pi[n+(2w-3)n_\downarrow]$. The inner boundary $Q_{h,+}^{(w)}$ is fixed by the down-spin density $n_\downarrow$, and scales linearly with the cycle index $w$. The width of the outer region reads $Q_{+}^{(w)}-Q_{h,+}^{(w)}=\pi(n_\uparrow-n_\downarrow)$, which depends only on the density difference between the two spin species and is insensitive to $w$. The polarization $P=(n_\uparrow-n_\downarrow)/n$ tunes these boundaries. At $P=0$, $n_\uparrow=n_\downarrow=n/2$, yielding $Q_{h,+}^{(w)}=Q_{+}^{(w)}=\pi n(w-1/2)$; the two boundaries coalesce into a single one and the outer region vanishes. In the fully polarized limit $P=1$, $n_\downarrow=0$, the inner boundary $Q_{h,+}^{(w)}$ collapses to zero and the inner fractional plateau disappears.

To highlight the non-thermal character of the FFS, Fig.~\ref{fig:k_rho}(a) compares these profiles with a thermal equilibrium state (ES) at the same energy. For $n=1$ and $P=0.4$ ($n_\downarrow=0.3$), the inner plateau height is $1/\pi$, $1/(3\pi)$, and $1/(5\pi)$ for $w=1,2,3$, respectively, while the outer plateau stays fixed at $1/(2\pi)$. In contrast, the equilibrium profile exhibits only thermally smeared Fermi surfaces, without fractional plateaus or sharp boundaries. These sharp fractional plateaus distinguish the adiabatic state from the smooth Fermi--Dirac distribution of the ES, verifying that it is a GGE-stabilized FFS rather than a thermally excited gas.

From the TBA equations~\eqref{eq:TBA}, in the limit $c\to \pm\infty$, the charge root density equals $1/(2\pi w)$ for $|k|\le Q_{h,\infty}^{(w)}$ and $1/(2\pi)$ for $Q_{h,\infty}^{(w)}<|k|\le Q_{\infty}^{(w)}$, with boundaries $Q_{h,\infty}^{(w)}=2\pi w n_\downarrow$ and $Q_{\infty}^{(w)}=\pi n+2\pi(w-1)n_\downarrow$. The inner plateau at $1/(2\pi w)$ constitutes the characteristic fractional signature of the strong-coupling state, while the outer region retains a uniform density $1/(2\pi)$.

Figure~\ref{fig:k_rho}(b) illustrates how the charge root density evolves across the first three interaction cycles under adiabatic tuning of the interaction strength: the inner plateau loses height while broadening, whereas the outer plateau retains a nearly unchanged height and width. This behavior can be partially understood from the discrete quasimomentum evolution displayed in Fig.~\ref{fig:k_rho}(c). In the inner region (marked by the yellow shaded area), each quasimomentum is initially doubly occupied by one spin-up and one spin-down particle. As the interaction is adiabatically ramped, these paired quasimomenta separate progressively and holes emerge between them. In the outer region (marked by the blue shaded area), quasimomenta are initially singly occupied by spin-up particles; the separation between adjacent quasimomenta barely changes and no holes form throughout the adiabatic process. This arises from the fact that the tunable interaction couples only spin-up and spin-down particles, with identical-spin particles governed purely by the Pauli exclusion principle.

\section{Spin-Resolved Momentum Distributions and OBDM}
\label{sec:momentum}

\begin{figure*}[t]
\centering
\includegraphics[width=\textwidth,keepaspectratio]{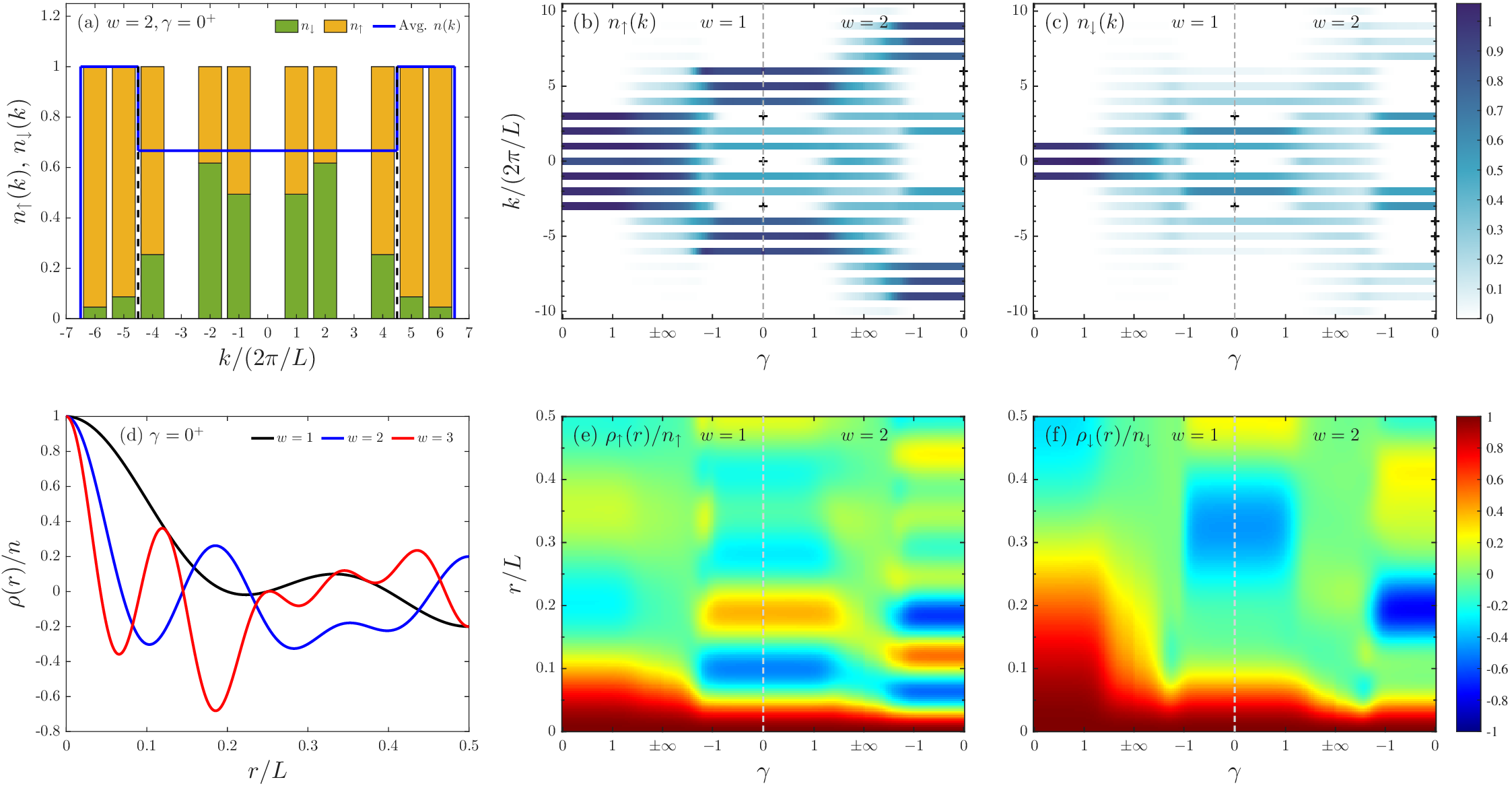}
\caption{Momentum distributions (a--c) and OBDMs (d--f) for $N=10$, $M=3$, $L=10$. In (a), dashed lines mark the inner boundaries, and the solid blue line denotes the result obtained by averaging separately within the inner and outer regions. In (b) and (c), black crosses ($+$) mark inner-region holes at $\gamma=0$. The OBDMs in (d)--(f) are plotted for \(0\le r/L\le 0.5\), with values for \(0.5<r/L\le 1\) inferred from symmetry about \(r/L=0.5\).}
\label{fig:n_rho}
\end{figure*}

In the noninteracting ground state on the discrete momentum lattice \(k_j = \frac{2\pi}{L}j\), the spin-down momentum distribution \(n_\downarrow(k_j)\) equals \(1\) for \(|j| \le \frac{M-1}{2}\), filling the inner region, and \(0\) otherwise; meanwhile, the spin-up momentum distribution \(n_\uparrow(k_j)\) equals \(1\) for \(|j| \le \frac{N-M-1}{2}\) and \(0\) otherwise. For example, for \(N=10\) and \(M=3\), the spin-down particles occupy the inner momenta \(j \in \{-1, 0, 1\}\), while the spin-up particles fill the wider range \(j \in \{-3, -2, \dots, 3\}\), as illustrated by the \(k_j\) configurations at the beginning of the interaction cycle (leftmost part) in Fig.~\ref{fig:k_rho}(c).

For the state at the beginning of the \(w\)-th cycle (\(\gamma=0^+\)) with \(w \ge 2\), the total momentum distribution is given by \(n(k) = \sum_{k_j \in K^{(w)}} \delta_{k, k_j}\). Here, the occupied quasimomenta set \(K^{(w)}\) is constructed by removing \(M\) regularly spaced hole blocks from an expanded discrete lattice \(k_j = \frac{2\pi}{L}j\) with \(j \in [-\mathcal{I}_+^{(w)}, \mathcal{I}_+^{(w)}]\) and the boundary \(\mathcal{I}_+^{(w)} =I^{(w)}-M/2= [N + (2w-3)M - 1]/2\). Each hole block is centered at \(\frac{2\pi}{L}(2w-1)q\) (with \(q \in \{J_\alpha^{(1)}\}\)) and contains \(2w-3\) consecutive sites. For example, for \(N=10\), \(M=3\), and \(w=2\), the holes are located at \(\frac{2\pi}{L}\{-3, 0, 3\}\), as illustrated by the holes at \(\gamma=0\) in Figs.~\ref{fig:k_rho}(c) and \ref{fig:n_rho}(a). As shown in Fig.~\ref{fig:n_rho}(a), the coarse-grained average of the momentum distribution (blue line) agrees with the thermodynamic limit result, being suppressed to \(2/3\) in the inner region due to the hole blocks, while remaining fully occupied (\(1\)) in the outer region for \(w=2\).

At \(\gamma=0^+\), the spin-resolved momentum distributions are
\(n_{\downarrow}(k)=\sum_{k_j\in K^{(w)}} p_j\,\delta_{k,k_j}\) and
\(n_{\uparrow}(k)=\sum_{k_j\in K^{(w)}} (1-p_j)\,\delta_{k,k_j}\),
where \(p_j\) is the spin-down occupancy probability of the orbital \(k_j\), and \(1-p_j\) is the corresponding spin-up probability. The spin rapidities \(\lambda_\alpha\) (\(\alpha=1,2,\dots,M\)) are determined by the transcendental equations
\(\displaystyle \sum_{j=1}^{N}(\lambda_\alpha-k_j)^{-1}
=2\sum_{\beta\neq\alpha}(\lambda_\alpha-\lambda_\beta)^{-1}\).
For a configuration \(A=(a_1,\dots,a_M)\) of \(M\) spin-down orbitals, the configuration weight is defined as
\(W_A=\sum_{\pi\in S_M}\prod_{r=1}^{M}(k_{a_r}-\lambda_{\pi(r)})^{-1}\),
where \(S_M\) is the permutation group of the \(M\) spin rapidities and \(\pi(r)\) specifies the rapidity assigned to the \(r\)-th orbital. The occupancy probability is then
\(p_j=\sum_{A:\,j\in A}|W_A|^2/\sum_A|W_A|^2\),
where the sum in the numerator runs over all \(M\)-orbital configurations \(A\) containing \(j\), i.e., over the remaining \(M-1\) orbital indices \(A\setminus\{j\}\) with \(j\) held fixed. Detailed derivations are given in the Supplemental Material (SM)~\cite{SM}.

In the ground state, spin-down particles exclusively occupy the orbitals in the inner region. However, as shown in Fig.~\ref{fig:n_rho}(a), for the noninteracting state after one cycle, spin-down particles populate not only the inner region but also the outer region, albeit with a lower single-orbital occupation probability in the latter. Meanwhile, spin-up particles also occupy both regions, with a larger occupation probability in the outer region. This behavior also holds for other \(w>2\), e.g., for \(w=3\), as illustrated at the end of the second cycle in Figs.~\ref{fig:n_rho}(b) and (c).

Under adiabatic interaction cycles, Figs.~\ref{fig:n_rho}(b) and (c) show the smooth evolution of spin-up and spin-down momentum distributions (see the SM~\cite{SM} for numerical procedures), featuring alternating holes and occupied segments. In the weak-interaction regime, both momentum distributions develop holes inside the inner region for \(w>1\). In the strong-interaction regime, they exhibit long tails without holes.

The OBDM at \(\gamma=0\) is obtained through Fourier transformation of the quasimomentum distribution. In terms of the relative coordinate \(r = y-x\), the spin-resolved OBDMs are \(\rho_{\downarrow}(r) = \frac{1}{L} \sum_{k_j \in K^{(w)}} p_j \mathrm{e}^{\mathrm{i}k_j r}\) and \(\rho_{\uparrow}(r) = \frac{1}{L} \sum_{k_j \in K^{(w)}} (1-p_j) \mathrm{e}^{\mathrm{i}k_j r}\). Defining the dimensionless variable \(\xi = \pi r/L\), the total OBDM, given by the sum of these components \(\rho(r) = \rho_{\downarrow}(r) + \rho_{\uparrow}(r)\), takes the form
\begin{equation}
\begin{aligned}
\rho(r)=\frac{1}{L}\Bigg\{ &
\frac{\sin\!\left([N+(2w-3)M]\xi\right)}{\sin(\xi)}\\
&-\frac{\sin\!\left[M(2w-1)\xi\right]}{\sin\!\left[(2w-1)\xi\right]}
\frac{\sin\!\left[(2w-3)\xi\right]}{\sin(\xi)}
\Bigg\}.
\end{aligned}
\label{eq:OBDM_c0}
\end{equation}
Here, the first term corresponds to the OBDM of a fully filled expanded Fermi sea, while the second term subtracts the contribution from the hole blocks.

Figure~\ref{fig:n_rho}(d) shows the OBDMs at the beginning of the first three cycles, exhibiting progressively denser Friedel oscillations as $w$ increases. This reduction in correlation length serves as a real-space signature of the higher quasimomentum components generated by the interaction cycles. The outer boundary of the finite-size system reads $Q_+^{(w)}=\mathcal{I}_+^{(w)} 2\pi/L$. For $N=10$ and $M=3$, $Q_+^{(w)}$ takes the values $3$, $6$, and $9$ times $2\pi/L$ for $w=1,2,3$. The numbers of peaks (valleys) of the OBDMs within \(0\le r/L\le 1\) are $3,6,9$, consistent with $Q_+^{(w)}L/(2\pi)$, where $r=0$ and $r=L$ are counted as one peak.

Under adiabatic interaction cycles, Figs.~\ref{fig:n_rho}(e) and (f) display the smooth evolution of the spin-up and spin-down OBDMs. In the weak-interaction regime, both OBDMs exhibit strong and more closely spaced Friedel oscillations. The number of peaks for the spin-up component coincides with that of the total OBDM, $Q_+^{(w)}L/(2\pi)$, whereas the spin-down component exhibits fewer peaks following the empirical scaling $(M-1)/2+(w-1)(M-2)$ for odd $M$ and $M\ge3$. In the strong-interaction regime, the Friedel oscillations become weak.

\section{Conclusion and Outlook}
\label{sec:conclusion}

In summary, adiabatic interaction cycles starting from the noninteracting ground state of the Yang--Gaudin Fermi gas yield highly excited eigenstates. Within the Bethe-ansatz framework and exploiting the continuity of quasimomenta and rapidities at the noninteracting point, we find that the charge quantum numbers contain $M$ regular hole-block structures, whereas the spin quantum numbers remain consecutively arranged and free of holes. In the thermodynamic limit, the associated charge occupation number displays a two-plateau structure: a flat fractional plateau $\theta_c=1/w$ in the inner region, while the outer region retains full occupation $\theta_c=1$. The spin occupation remains a Fermi-sea distribution, with unit occupation throughout the spin Fermi sea and zero outside. For the noninteracting adiabatic states, we derive explicit expressions for the charge root density and momentum distributions; these inherit the two-plateau structure and feature fractional occupation within the inner region. For finite systems, under adiabatic interaction cycles, the momentum distributions of both spin components show alternating holes and occupied segments inside the inner region, and the OBDMs develop progressively denser Friedel oscillations. These signatures differ fundamentally from those of thermal equilibrium states.

Several promising directions remain for future investigation. SU($N$) spinor Fermi gases with nested BA may host richer multi-sector fractionalization patterns. It would also be worthwhile to explore the stability of fractional Fermi seas under nonintegrable perturbations and long-range interactions. Furthermore, the predicted two-plateau FFS structure in the momentum distributions and the accompanying Friedel oscillations in the OBDMs can be probed in 1D $^{6}\text{Li}$ or $^{40}\text{K}$ Fermi gases using available Feshbach resonance techniques. Recent root density measurements in 1D Bose gases~\cite{Weiss2020} indicate that the root density $\rho_c(k)$ predicted in this work can be readily extracted via time-of-flight (TOF) expansion. These predictions are therefore directly testable in present 1D cold-atom experiments and may illuminate the properties of FFS in SU($N$) integrable systems.

\textit{Note added.} A related work by Liu and Guan~\cite{LiuGuan2026} studies fractional exclusion statistics in interaction cycles of two-component Fermi and Bose gases via quantum holonomy.

\begin{acknowledgments}
This work was supported by the National Natural Science Foundation of China (NSFC) Grants No.~12461160324 and No.~12474492.
\end{acknowledgments}

\clearpage
%=================== Supplemental Material ===================
\onecolumngrid
\setcounter{section}{0}
\setcounter{equation}{0}
\setcounter{figure}{0}
\setcounter{table}{0}
\setcounter{secnumdepth}{3}
\renewcommand{\thesection}{S\Roman{section}}
\renewcommand{\theequation}{S\arabic{equation}}
\renewcommand{\thefigure}{S\arabic{figure}}
\renewcommand{\theHsection}{SM.\arabic{section}}
\renewcommand{\theHequation}{SM.\arabic{equation}}
\renewcommand{\theHfigure}{SM.\arabic{figure}}

\section*{Supplemental Material for ``Fractional Fermi Seas in the One-Dimensional Yang--Gaudin Fermi Gas via Interaction Cycles''}

This Supplemental Material provides detailed derivations of the ground state and adiabatically evolved states at $c=0$, as well as the Monte Carlo procedure for arbitrary interaction strengths.
%%%%%%%%%%%%%%%%%%%%%%%%%%%%%%%%%%%%%%%%%%%%%%%%%%%%%%%%%%%%%%%%
\section{BA Equations and Bethe-ansatz Wave Function}
\label{sec:sm-ba}

We consider $N$ fermions on a ring of length $L$, with $M$ spin-down and $N-M$ spin-up particles. The coordinates of the spin-down and spin-up fermions are $X=(x_{1},\dots,x_{M})$ and $Y=(x_{M+1},\dots,x_{N})$, respectively. In the ordered sector $x_{1}<\cdots<x_{N}$, the wave function takes the nested form~\cite{Takahashi1971sm}
\begin{equation}
\tilde{\Psi}_{c}\propto\sum_{P\in S_{N}}\sgn(P)\sum_{R\in S_{M}}A(R)\prod^{M}_{a=1}F_{P}\left(a,\lambda_{R_{a}}\right)\mathrm{e}^{\mathrm{i}\sum^{N}_{r=1}k_{P_{r}}x_{r}},
\label{eq:sm-nested}
\end{equation}
where $P\in S_{N}$ and $R\in S_{M}$ denote the permutations of the charge quasimomenta $\{k_{j}\}_{j=1}^{N}$ and the spin rapidities $\{\lambda_{\alpha}\}_{\alpha=1}^{M}$, respectively, and $\sgn(P)$ is the sign of the permutation $P$. The spin amplitude $A(R)$ is
\begin{equation}
A(R)=\sgn(R)\prod_{a<b}\left(\lambda_{R_{a}}-\lambda_{R_{b}}-\mathrm{i}c\right),
\label{eq:sm-spin-amplitude}
\end{equation}
and the spin-dependent factor reads
\begin{equation}
F_{P}(a,\lambda)=\prod_{r<a}\left(k_{P_{r}}-\lambda+\mathrm{i}c'\right)\prod_{r>a}\left(k_{P_{r}}-\lambda-\mathrm{i}c'\right),
\label{eq:sm-nested-spin-factor}
\end{equation}
where $a=1,\dots,M$ and $c'=c/2$.

For fixed $R$, we reorganize the product $\prod_{a}F_{P}(a,\lambda_{R_{a}})$, which is indexed by the spin position $a$, into a product indexed by the charge position $r$ at which $k_{P_{r}}$ appears in the permutation $P$. This regrouping is the key step toward recasting Eq.~\eqref{eq:sm-nested} into a determinant form. The product then factorizes as
\begin{equation}
\prod_{a=1}^{M}F_{P}(a,\lambda_{R_{a}})=\prod_{r=1}^{N}B^{(r)}_{R}(k_{P_{r}}),
\end{equation}
where the row weight is defined by
\begin{equation}
B^{(r)}_{R}(k)=\prod_{a>r}(k-\lambda_{R_{a}}+\mathrm{i}c')\prod_{a<r}(k-\lambda_{R_{a}}-\mathrm{i}c'),\quad r\leq M,
\label{eq:sm-original-row-weight}
\end{equation}
and, for the remaining rows $r>M$, by
\begin{equation}
B^{(r)}_{R}(k)=H(k)\equiv\prod^{M}_{a=1}\left(k-\lambda_{a}-\mathrm{i}c'\right).
\label{eq:sm-common-factor}
\end{equation}
With this factorization, the sum over $P$ in Eq.~\eqref{eq:sm-nested}, including the permutation sign $\sgn(P)$, is recognized as the determinant of $[B^{(r)}_{R}(k_{j})\mathrm{e}^{\mathrm{i}k_{j}x_{r}}]$.

Factoring $H(k_{j})$ from column $j$ yields a common factor $\prod_{j}H(k_{j})$ that is independent of both $R$ and the coordinates. Absorbing this factor into the overall normalization gives
\begin{equation}
\tilde{\Psi}_{c}=\sum_{R\in S_{M}}A(R)\tilde{D}_{R},\quad \tilde{D}_{R}\equiv\det\mathcal{B}_{R}.
\label{eq:sm-bethe-determinants}
\end{equation}
For a fixed rapidity permutation $R$, the matrix elements of $\mathcal{B}_R$ are
\begin{equation}
(\mathcal{B}_{R})_{aj}=\begin{cases}
d^{(a)}_{R}(k_{j})\mathrm{e}^{\mathrm{i}k_{j}x_{a}}, & a\leq M,\\
\mathrm{e}^{\mathrm{i}k_{j}x_{a}}, & a>M,
\end{cases}
\label{eq:sm-bethe-matrix}
\end{equation}
where $d^{(a)}_{R}(k)\equiv B^{(a)}_{R}(k)/H(k)$ is the weight of row $a$ for $a\leq M$.

As an explicit illustration, for $M=2$ the two rapidity permutations reduce Eq.~\eqref{eq:sm-bethe-determinants} to
\begin{equation}
\tilde{\Psi}_{c}=(\lambda_{1}-\lambda_{2}-\mathrm{i}c)\tilde{D}_{12}+(\lambda_{1}-\lambda_{2}+\mathrm{i}c)\tilde{D}_{21}.
\label{eq:sm-bethe-m2}
\end{equation}
For the rapidity ordering $(\lambda_1,\lambda_2)$, the determinant $\tilde{D}_{12}$ takes the form
\begin{equation}
\tilde{D}_{12}=\begin{vmatrix}f_{12}(k_{1})\mathrm{e}^{\mathrm{i}k_{1}x_{1}} & \cdots & f_{12}(k_{N})\mathrm{e}^{\mathrm{i}k_{N}x_{1}}\\
g_{12}(k_{1})\mathrm{e}^{\mathrm{i}k_{1}x_{2}} & \cdots & g_{12}(k_{N})\mathrm{e}^{\mathrm{i}k_{N}x_{2}}\\
\mathrm{e}^{\mathrm{i}k_{1}x_{3}} & \cdots & \mathrm{e}^{\mathrm{i}k_{N}x_{3}}\\
\vdots & \ddots & \vdots\\
\mathrm{e}^{\mathrm{i}k_{1}x_{N}} & \cdots & \mathrm{e}^{\mathrm{i}k_{N}x_{N}}
\end{vmatrix},
\end{equation}
where
\begin{equation}
f_{12}(k)=\frac{k-\lambda_{2}+\mathrm{i}c'}{\left(k-\lambda_{1}-\mathrm{i}c'\right)\left(k-\lambda_{2}-\mathrm{i}c'\right)},\quad g_{12}(k)=\frac{1}{k-\lambda_{2}-\mathrm{i}c'}.
\end{equation}
The determinant $\tilde{D}_{21}$ follows by exchanging $\lambda_{1}$ and $\lambda_{2}$.

The charge quasimomenta \(k_j\) and spin rapidities \(\lambda_\alpha\) are determined by the BA equations, with \(j=1,\dots,N\) and \(\alpha=1,\dots,M\). Under periodic boundary conditions (PBC), these equations read~\cite{Gaudin1967sm,Yang1967sm}
\begin{equation}
\mathrm{e}^{\mathrm{i}k_{j}L}=\prod^{M}_{\alpha=1}\frac{k_{j}-\lambda_{\alpha}+\mathrm{i}c'}{k_{j}-\lambda_{\alpha}-\mathrm{i}c'},
\qquad j=1,\dots,N,
\label{eq:sm-ba-charge}
\end{equation}
\begin{equation}
\prod^{N}_{j=1}{\frac{\lambda_{\alpha}-k_{j}+\mathrm{i}c'}{\lambda_{\alpha}-k_{j}-\mathrm{i}c'}}=-\prod^{M}_{\beta=1}\frac{\lambda_{\alpha}-\lambda_{\beta}+\mathrm{i}c}{\lambda_{\alpha}-\lambda_{\beta}-\mathrm{i}c},
\qquad \alpha=1,\dots,M.
\label{eq:sm-ba-spin}
\end{equation}
Here \(c'=c/2\). Under antiperiodic boundary conditions (ABC), the right-hand side of the charge equation acquires an overall minus sign, while the spin equation remains unchanged. Taking the logarithm of Eqs.~\eqref{eq:sm-ba-charge} and~\eqref{eq:sm-ba-spin}, we obtain
\begin{equation}
k_{j}L=2\pi I_{j}-2\sum^{M}_{\alpha=1}\arctan\frac{k_{j}-\lambda_{\alpha}}{c'},
\qquad j=1,\dots,N,
\label{eq:sm-ba-log-charge}
\end{equation}
\begin{equation}
\sum^{N}_{j=1}\arctan\frac{\lambda_{\alpha}-k_{j}}{c'}=\pi J_{\alpha}+\sum^{M}_{\beta=1}\arctan\frac{\lambda_{\alpha}-\lambda_{\beta}}{c},
\qquad \alpha=1,\dots,M.
\label{eq:sm-ba-log-spin}
\end{equation}
Equivalently, ABC shifts \(I_j\) by half a unit relative to PBC, i.e., \(I_j\in\mathbb{Z}+(M+1)/2\) instead of \(\mathbb{Z}+M/2\), while \(J_\alpha\in\mathbb{Z}+(N-M+1)/2\) is unchanged. In both conventions, the initial ground state is specified by the charge quantum numbers \(I_{j}=(N+1)/2-j\) for \(j=1,\dots,N\) and the spin quantum numbers \(J_{\alpha}=(M+1)/2-\alpha\) for \(\alpha=1,\dots,M\).

\section{Ground State around $c=0$: the $M=2$ Case}
\label{sec:sm-ground-m2}

This section derives the ground-state wave function in the weakly repulsive limit $c\to0^{+}$ for $M=2$, and evaluates from it the spin-resolved OBDMs and momentum distributions. The resulting Slater-determinant structure is then extended to arbitrary $M$ in the next section.

Since \(M=2\) is even, we adopt the antiperiodic boundary condition (ABC) convention, under which the charge quantum numbers \(I_{j}\) are shifted by half a unit relative to the PBC convention. The two spin-down orbitals are then \(q_1=-\pi/L\) and \(q_2=+\pi/L\), both of which are also occupied by spin-up fermions. For weak repulsive interaction, we label these two orbitals by \(\alpha=1,2\) and write the corresponding spin rapidities and paired charge quasimomenta as
\begin{equation}
\lambda_{\alpha}=q_{\alpha}+\ell_{\alpha},\qquad
k_{\alpha,s}=q_{\alpha}+\epsilon_{\alpha,s},\qquad s=\pm1,
\label{eq:sm-m2-variables}
\end{equation}
where \(\ell_{\alpha}=O(c)\) is the offset of the spin rapidity from its free value \(q_{\alpha}\), and \(\epsilon_{\alpha,s}\) denotes the shift of the charge quasimomentum paired with \(q_{\alpha}\). Expanding Eq.~\eqref{eq:sm-ba-log-charge} about \(q_{\alpha}\), and noting that the other spin rapidity contributes only an \(O(c)\) correction, the leading-order condition for \(\epsilon_{\alpha,s}\) reads
\begin{equation}
L\epsilon_{\alpha,s}\simeq \frac{c}{\epsilon_{\alpha,s}-\ell_{\alpha}},
\label{eq:sm-eps-leading}
\end{equation}
i.e., \(\epsilon_{\alpha,s}(\epsilon_{\alpha,s}-\ell_{\alpha})\simeq c/L\). Hence
\begin{equation}
k_{\alpha,s}=q_{\alpha}+s\delta+O(c),\qquad
\delta=\sqrt{c/L},\qquad s=\pm1,\quad \alpha=1,2.
\label{eq:sm-ground-m2-paired-roots}
\end{equation}

The remaining \(N-4\) roots tend to the other occupied spin-up momenta. For the row weights defined in Eq.~\eqref{eq:sm-bethe-matrix}, we find \(d^{(a)}_{R}(k_{\alpha,s})=(s\delta)^{-1}+O(1)\) if \(R_{a}=\alpha\), and \(d^{(a)}_{R}(k_{\alpha,s})=O(1)\) otherwise. Consequently, only columns containing one root from each pair can contribute at order \(\delta^{-2}\). For the two rapidity permutations, the amplitudes \(A(12)=\lambda_{1}-\lambda_{2}-\mathrm{i}c\) and \(A(21)=\lambda_{1}-\lambda_{2}+\mathrm{i}c\) both approach \(V_{2}=q_{1}-q_{2}\). Expanding the first two rows of Eq.~\eqref{eq:sm-bethe-determinants}, the sum of the leading two-column minors for a choice \((s_{1},s_{2})\) reads
\begin{equation}
\frac{V_{2}}{s_{1}s_{2}\delta^{2}}
\begin{vmatrix}
\mathrm{e}^{\mathrm{i}q_{1}x_{1}} & \mathrm{e}^{\mathrm{i}q_{2}x_{1}}\\
\mathrm{e}^{\mathrm{i}q_{1}x_{2}} & \mathrm{e}^{\mathrm{i}q_{2}x_{2}}
\end{vmatrix}.
\label{eq:sm-m2-leading-minor}
\end{equation}

In the \(c\to0^+\) limit, the complementary determinant reduces to the spin-up free determinant \(\Delta_{\mathcal{K}_\uparrow}\), because one root from each special pair remains unselected. Here \(\mathcal{K}_\downarrow=\{q_1,q_2\}\) and \(\mathcal{K}_\uparrow\) denote the occupied spin-down and spin-up orbital sets, respectively, with \(|\mathcal{K}_\downarrow|=2\) and \(|\mathcal{K}_\uparrow|=N-2\). For any orbital set \(K\) and the associated coordinate set \(Z=(z_1,\ldots,z_{|K|})\), \(|K|\) is the cardinality of \(K\), and
\begin{equation}
\Delta_K(Z)=\det_{k\in K,\;a=1,\ldots,|K|}\!\left[\mathrm{e}^{\mathrm{i}kz_a}\right],
\qquad
D_K(Z)=\frac{1}{L^{|K|/2}\sqrt{|K|!}}\,\Delta_K(Z),
\end{equation}
where \(k\) labels the occupied quasimomenta, \(z_a\) are the particle coordinates, \(L\) is the ring length, and \(\phi_k(z)=\mathrm{e}^{\mathrm{i}kz}/\sqrt{L}\) are the normalized single-particle orbitals.

For selected columns \(m<n\), the Laplace-expansion sign \((-1)^{m+n+3}\) changes sign whenever a selected root is switched within its adjacent pair. This sign change is simultaneously canceled by the sign change of \(1/(s_1s_2)\); consequently, all four choices add rather than cancel. All other minors are subleading. Therefore, up to a coordinate-independent overall sign \(\eta_2=\pm1\),
\begin{equation}
\tilde{\Psi}_c\simeq
\eta_2\,\frac{4V_2}{\delta^2}\,
\Delta_{\mathcal{K}_\downarrow}(X)\Delta_{\mathcal{K}_\uparrow}(Y),
\qquad
\Psi^{(2)}_0
=
D_{\mathcal{K}_\downarrow}(X)D_{\mathcal{K}_\uparrow}(Y).
\label{eq:sm-ground-m2-wavefunction}
\end{equation}
Here \(\tilde{\Psi}_c\) is the unnormalized Bethe wave function, and \(\Psi^{(2)}_0\) is the normalized noninteracting ground-state wave function in the limit \(c\to0^+\). The scalar prefactor, including \(\eta_2\), disappears upon normalization.

We now evaluate the OBDMs from the normalized ground-state wave function. For the spin-down component,
\begin{equation}
\rho^{(2)}_{\downarrow,0}(x,y)=2\int^{L}_{0}\mathrm{d}x_{2}\int_{[0,L]^{N-2}}\mathrm{d}x_{3}\cdots \mathrm{d}x_{N}\,\Psi^{(2)*}_{0}(x,x_{2},\dots,x_{N})\Psi^{(2)}_{0}(y,x_{2},\dots,x_{N}).
\label{eq:sm-ground-m2-obdm-down-definition}
\end{equation}
Since the spin-up Slater determinant is normalized, the integration over the spin-up coordinates gives unity, and
\begin{equation}
\rho^{(2)}_{\downarrow,0}(x,y)=2\int^{L}_{0}\mathrm{d}z\,D^{\downarrow*}(x,z)D^{\downarrow}(y,z),
\end{equation}
where the normalized two-particle Slater determinant is
\begin{equation}
D^{\downarrow}(x,z)=\frac{1}{\sqrt{2}}\left[\phi_{q_{1}}(x)\phi_{q_{2}}(z)-\phi_{q_{2}}(x)\phi_{q_{1}}(z)\right].
\end{equation}
Using the orthogonality of the single-particle orbitals, the cross terms vanish, yielding
\begin{equation}
\rho^{(2)}_{\downarrow,0}(x,y)=\sum^{2}_{\alpha=1}\phi^{*}_{q_{\alpha}}(x)\phi_{q_{\alpha}}(y).
\label{eq:sm-ground-m2-obdm-down-orbitals}
\end{equation}

Similarly, the spin-up OBDM is
\begin{equation}
\rho^{(2)}_{\uparrow,0}(x,y)=(N-2)\int_{[0,L]^{N-1}}\mathrm{d}x_{1}\mathrm{d}x_{2}\mathrm{d}x_{4}\cdots \mathrm{d}x_{N}\,\Psi^{(2)*}_{0}(x_{1},x_{2},x,x_{4},\dots,x_{N})\Psi^{(2)}_{0}(x_{1},x_{2},y,x_{4},\dots,x_{N}).
\label{eq:sm-ground-m2-obdm-up-definition}
\end{equation}
The integration over the spin-down coordinates gives unity, hence
\begin{equation}
\rho^{(2)}_{\uparrow,0}(x,y)=(N-2)\int_{[0,L]^{N-3}}\mathrm{d}x_{4}\cdots \mathrm{d}x_{N}\,D^{\uparrow*}(x,x_{4},\dots,x_{N})D^{\uparrow}(y,x_{4},\dots,x_{N}).
\end{equation}
Expanding the spin-up Slater determinant along its first row and using the orthogonality of the remaining determinants, we obtain
\begin{equation}
\rho^{(2)}_{\uparrow,0}(x,y)=\sum_{p\in\mathcal{K}_{\uparrow}}\phi^{*}_{p}(x)\phi_{p}(y).
\label{eq:sm-ground-m2-obdm-up-orbitals}
\end{equation}

Substituting the normalized plane-wave orbitals and defining the relative coordinate $r=y-x$, we find
\begin{align}
\rho^{(2)}_{\downarrow,0}(r) & =\frac{2}{L}\cos\left(\frac{\pi r}{L}\right),\label{eq:sm-ground-m2-obdm-down}\\
\rho^{(2)}_{\uparrow,0}(r) & =\frac{\sin[(N-2)\pi r/L]}{L\sin(\pi r/L)}.\label{eq:sm-ground-m2-obdm-up}
\end{align}
The total OBDM is therefore
\begin{equation}
\rho^{(2)}_{0}(r)=\rho^{(2)}_{\downarrow,0}(r)+\rho^{(2)}_{\uparrow,0}(r)=\frac{\sin(2\pi r/L)+\sin[(N-2)\pi r/L]}{L\sin(\pi r/L)}.
\label{eq:sm-ground-m2-obdm-total}
\end{equation}

With the OBDM convention in Eqs.~\eqref{eq:sm-ground-m2-obdm-down-definition} and \eqref{eq:sm-ground-m2-obdm-up-definition}, the discrete momentum distribution is
\begin{equation}
n^{(2)}_{\sigma,0}(k)=\int^{L}_{0}\mathrm{d}x\int^{L}_{0}\mathrm{d}y\,\phi_{k}(x)\rho^{(2)}_{\sigma,0}(x,y)\phi^{*}_{k}(y),
\qquad \sigma=\downarrow,\uparrow.
\label{eq:sm-momentum-definition}
\end{equation}
Substituting the orbital sums and using the orthogonality of the single-particle orbitals, we obtain the spin-down momentum distribution
\begin{equation}
n^{(2)}_{\downarrow,0}(k)=\begin{cases}
1, & k=\pm\pi/L,\\
0, & \text{otherwise}.
\end{cases}
\label{eq:sm-ground-m2-momentum-down}
\end{equation}
Similarly, the spin-up momentum distribution is
\begin{equation}
n^{(2)}_{\uparrow,0}(k)=\begin{cases}
1, & k\in\mathcal{K}_{\uparrow},\\
0, & \text{otherwise}.
\end{cases}
\label{eq:sm-ground-m2-momentum-up}
\end{equation}
The total momentum distribution is the sum of the two spin components,
\begin{equation}
n^{(2)}_{0}(k)=n^{(2)}_{\downarrow,0}(k)+n^{(2)}_{\uparrow,0}(k)=\begin{cases}
2, & k\in\mathcal{K}_{\downarrow},\\
1, & k\in\mathcal{K}_{\uparrow}\setminus\mathcal{K}_{\downarrow},\\
0, & \text{otherwise}.
\end{cases}
\label{eq:sm-ground-m2-momentum-total}
\end{equation}

\section{Ground State around $c=0$: Extension to $M=3$ and Arbitrary $M$}
\label{sec:sm-ground-general}

The occupied momentum sets for the two spin components are
\begin{equation}
\mathcal{K}_{\sigma}=\left\{ \frac{2\pi}{L}\left(a-\frac{N_{\sigma}+1}{2}\right):a=1,\dots,N_{\sigma}\right\} ,\quad\mathcal{K}_{\downarrow}\subseteq\mathcal{K}_{\uparrow}.
\label{eq:sm-ground-occupied-sets}
\end{equation}
Following the derivation for $M=2$, we extend the paired-root structure to $M$ spin-down particles. In the weak-coupling limit, the spin rapidities and the associated special charge roots satisfy
\begin{equation}
\lambda_{\alpha}=q_{\alpha}+O(c),\qquad k_{\alpha,s}=q_{\alpha}+s\delta+O(c),\quad s=\pm1,
\label{eq:sm-ground-general-paired-roots}
\end{equation}
where $q_{\alpha}\in\mathcal{K}_{\downarrow}$ and $\delta=\sqrt{c/L}$~\cite{Oelkers2006sm}. When all occupied spin-down orbitals are also occupied by spin-up particles, there are $M$ pairs of special charge roots and $N-2M$ regular charge roots.

We now expand the first $M$ rows of Eq.~\eqref{eq:sm-bethe-determinants}. For fixed $s=(s_{1},\dots,s_{M})$, the sum over rapidity permutations approaches
\begin{equation}
\sum_{R}A(R)T^{(R)}_{s}\sim\frac{V_{M}}{\delta^{M}\prod_{\alpha}s_{\alpha}}\Delta^{\downarrow}_{\mathcal{K}_{\downarrow}},\quad V_{M}=\prod_{\alpha<\beta}\left(q_{\alpha}-q_{\beta}\right),
\end{equation}
where $T^{(R)}_{s}$ is the selected $M\times M$ minor. In the weak-coupling limit, $A(R)\to V_{M}$, and the permutation signs in the minors generate the spin-down Slater determinant. To obtain a contribution of order $\delta^{-M}$, each of the $M$ spin-down rows must provide a singular factor of order $\delta^{-1}$. This is possible only when one charge root is selected from each of the $M$ special root pairs; if two roots are selected from the same pair, or if a regular root is selected, fewer than $M$ singular factors can be obtained.

Therefore, only the $2^{M}$ selections containing exactly one root from each special root pair contribute to the normalized wave function in the noninteracting limit. The sign of the Laplace expansion is $(-1)^{M(M+1)/2+\sum^{M}_{\alpha=1}j_{\alpha}}$, where $j_{\alpha}$ is the column index of the selected charge root from the $\alpha$th special root pair. Since the two roots in each pair occupy adjacent columns, replacing $k_{\alpha,-}$ with $k_{\alpha,+}$ changes the sign of the Laplace expansion. Meanwhile, the singular factor $1/(s_{\alpha}\delta)$ also changes its sign. These two sign changes cancel each other, leaving the overall sign unchanged. Hence all $2^{M}$ leading contributions share the same overall sign, denoted by $\eta_{M}$, and add without cancellation. This gives
\begin{equation}
\tilde{\Psi}_{c}\sim2^{M}\eta_{M}V_{M}\delta^{-M}\Delta^{\downarrow}_{\mathcal{K}_{\downarrow}}\Delta^{\uparrow}_{\mathcal{K}_{\uparrow}},\quad\Psi^{(M)}_{0}=D^{\downarrow}_{\mathcal{K}_{\downarrow}}(X)D^{\uparrow}_{\mathcal{K}_{\uparrow}}(Y).
\label{eq:sm-ground-general-wavefunction}
\end{equation}

For $M=3$, the six rapidity permutations combine into a three-particle determinant, and the eight dominant column choices scale as $c^{-3/2}$. Explicitly,
\begin{equation}
\Psi^{(3)}_{0}=\frac{1}{\sqrt{6}}\begin{vmatrix}\phi_{-Q}(x_{1}) & \phi_{0}(x_{1}) & \phi_{Q}(x_{1})\\
\phi_{-Q}(x_{2}) & \phi_{0}(x_{2}) & \phi_{Q}(x_{2})\\
\phi_{-Q}(x_{3}) & \phi_{0}(x_{3}) & \phi_{Q}(x_{3})
\end{vmatrix}D^{\uparrow}_{\mathcal{K}_{\uparrow}}(Y),\quad Q=2\pi/L.
\label{eq:sm-ground-m3-wavefunction}
\end{equation}

To evaluate the OBDMs, we use the single-row expansion of a normalized $s$-particle determinant,
\begin{equation}
D_{K}(x,Z)=\frac{1}{\sqrt{s}}\sum^{s}_{a=1}(-1)^{1+a}\phi_{k_{a}}(x)D_{K\backslash k_{a}}(Z).
\end{equation}
Orthogonality of the remaining Slater determinants gives $s\int D^{*}_{K}(x,Z)D_{K}(y,Z)\mathrm{d}Z=\sum_{k\in K}\phi^{*}_{k}(x)\phi_{k}(y)$. Combining this identity with the ground-state wave function in Eq.~\eqref{eq:sm-ground-general-wavefunction} and the occupied momentum sets in Eq.~\eqref{eq:sm-ground-occupied-sets}, we obtain the three ground-state OBDMs
\begin{equation}
\rho^{(M)}_{\downarrow,0}(r)=\frac{\sin(M\pi r/L)}{L\sin(\pi r/L)},\quad\rho^{(M)}_{\uparrow,0}(r)=\frac{\sin[(N-M)\pi r/L]}{L\sin(\pi r/L)},
\end{equation}
\begin{equation}
\rho^{(M)}_{0}(r)=\frac{\sin(M\pi r/L)+\sin[(N-M)\pi r/L]}{L\sin(\pi r/L)}.
\label{eq:sm-ground-general-obdm-total}
\end{equation}
The corresponding momentum distributions are
\begin{equation}
n^{(M)}_{\downarrow,0}(k)=\mathbf{1}_{k\in\mathcal{K}_{\downarrow}},\quad
n^{(M)}_{\uparrow,0}(k)=\mathbf{1}_{k\in\mathcal{K}_{\uparrow}},
\label{eq:sm-ground-general-momentum-spin}
\end{equation}
\begin{equation}
n^{(M)}_{0}(k)=\begin{cases}
2, & k\in\mathcal{K}_{\downarrow},\\
1, & k\in\mathcal{K}_{\uparrow}\backslash\mathcal{K}_{\downarrow},\\
0, & k\notin\mathcal{K}_{\uparrow},
\end{cases}
\label{eq:sm-ground-general-momentum-total}
\end{equation}
where \(\mathbf{1}_{k\in\mathcal{K}_{\sigma}}\) is the indicator function, equal to \(1\) if \(k\in\mathcal{K}_{\sigma}\) and \(0\) otherwise (\(\sigma=\downarrow,\uparrow\)).

For $M=3$, $\mathcal{K}_{\downarrow}=\{-Q,0,Q\}$ and $\mathcal{K}_{\uparrow}=\{Qj:j=-(N-4)/2,\dots,(N-4)/2\}$. Summing over the occupied momenta for each spin gives the spin-resolved OBDMs
\begin{equation}
\rho^{(3)}_{\downarrow,0}(r)=\frac{1+2\cos(Qr)}{L},\quad\rho^{(3)}_{\uparrow,0}(r)=\frac{\sin[(N-3)\pi r/L]}{L\sin(\pi r/L)}.
\label{eq:sm-ground-m3-obdm-spin}
\end{equation}
The sum of the two spin components gives the total OBDM
\begin{equation}
\rho^{(3)}_{0}(r)=\frac{1+2\cos(Qr)}{L}+\frac{\sin[(N-3)\pi r/L]}{L\sin(\pi r/L)}.
\label{eq:sm-ground-m3-obdm-total}
\end{equation}
Fourier transforming each spin component in Eq.~\eqref{eq:sm-ground-m3-obdm-spin} gives the corresponding momentum distribution,
\begin{equation}
n^{(3)}_{\downarrow,0}(k)=\delta_{k,-Q}+\delta_{k,0}+\delta_{k,Q},\quad n^{(3)}_{\uparrow,0}(k)=\mathbf{1}_{k\in\mathcal{K}_{\uparrow}}.
\label{eq:sm-ground-m3-momentum-spin}
\end{equation}
Both spin species occupy $k=-Q,0,Q$, so the total occupation is
\begin{equation}
n^{(3)}_{0}(k)=\begin{cases}
2, & k=-Q,0,Q,\\
1, & k\in\mathcal{K}_{\uparrow}\backslash\{-Q,0,Q\},\\
0, & k\notin\mathcal{K}_{\uparrow}.
\end{cases}
\end{equation}
All coincident-point limits are taken by continuity: $\rho_{\downarrow,0}(0)=M/L$, $\rho_{\uparrow,0}(0)=(N-M)/L$, and $\rho_{0}(0)=N/L$.

\section{Adiabatically Evolved States around $c=0$: the $M=2$ Case}
\label{sec:sm-excited-m2}

This section derives the noninteracting limit of the adiabatically evolved state for $M=2$, following the same logic as the ground-state analysis in Sec.~\ref{sec:sm-ground-m2}, but now for a state whose limiting charge momenta and rapidities are all distinct. From the resulting wave function we extract the spin-resolved OBDMs and momentum distributions.

Unlike the ground state, the evolved branch considered here has $N$ distinct limiting charge momenta $k^{(0)}_{j}$ and distinct limiting rapidities $\lambda_{\alpha}=\lambda^{(0)}_{\alpha}$, with $k^{(0)}_{j}\neq\lambda_{\alpha}$. Expanding the charge equation on the chosen boundary branch and Eq.~\eqref{eq:sm-ba-spin} to first order in $c$ gives
\begin{equation}
k_{j}=k^{(0)}_{j}+\frac{c}{L}\sum^{M}_{\alpha=1}\frac{1}{k^{(0)}_{j}-\lambda_{\alpha}}+O\left(c^{2}\right),
\end{equation}
\begin{equation}
\sum^{N}_{j=1}\frac{1}{\lambda_{\alpha}-k^{(0)}_{j}}=2\sum_{\beta\neq\alpha}\frac{1}{\lambda_{\alpha}-\lambda_{\beta}},\quad\alpha=1,\dots,M.
\label{eq:sm-free-rapidity-equation}
\end{equation}
The rapidity equation follows by comparing the $\mathrm{i}c$ term on the left-hand side of Eq.~\eqref{eq:sm-ba-spin} with the $2\mathrm{i}c$ term on its right-hand side. The appropriate solution is selected by the adiabatic Bethe branch rather than by the equation alone. For $M=2$ and symmetric charge momenta $\{\pm p_{i}\}$, taking $\lambda_{1}=-\lambda_{2}=\lambda$ gives $2\lambda^{2}\sum^{N/2}_{i=1}(\lambda^{2}-p^{2}_{i})^{-1}=1$.

In the remainder of this section, $k_{j}$ denotes the limiting momentum. In the free limit, the spin amplitudes become equal and the row weights reduce to $1/(k_{j}-\lambda_{R_{a}})$; the coordinate-dependent scattering phases disappear, leaving a global free-limit expression $\Psi^{(2)}_{ex}\propto D^{(0)}_{12}+D^{(0)}_{21}$. Here the first two rows of $D^{(0)}_{12}$ are $\phi_{k_{j}}(x_{1})/(k_{j}-\lambda_{1})$ and $\phi_{k_{j}}(x_{2})/(k_{j}-\lambda_{2})$, the remaining rows are unweighted orbitals, and the second determinant exchanges the two rapidities.

Expanding along the first two rows, for any selected columns $m<n$, the sum of the two minors is $W_{mn}[\phi_{k_{m}}(x_{1})\phi_{k_{n}}(x_{2})-\phi_{k_{n}}(x_{1})\phi_{k_{m}}(x_{2})]$, where
\begin{equation}
W_{mn}=\frac{1}{\left(k_{m}-\lambda_{1}\right)\left(k_{n}-\lambda_{2}\right)}+\frac{1}{\left(k_{m}-\lambda_{2}\right)\left(k_{n}-\lambda_{1}\right)}.
\label{eq:sm-excited-m2-weight}
\end{equation}
Let $D^{\downarrow}_{mn}$ use the two selected orbitals and $D^{\uparrow}_{mn}$ use all remaining $N-2$ orbitals, both normalized. 
The excited-state wave function then becomes
\begin{equation}
\Psi^{(2)}_{ex}=\frac{1}{\sqrt{Z_{2}}}\sum_{m<n}(-1)^{m+n+3}W_{mn}D^{\downarrow}_{mn}D^{\uparrow}_{mn},\quad Z_{2}=\sum_{m<n}\left|W_{mn}\right|^{2},
\label{eq:sm-excited-m2-wavefunction}
\end{equation}
where the normalization follows from the orthonormality of the normalized Slater determinants,
\begin{equation}
\int \left[D^{\sigma}_{mn}(Z)\right]^{*}D^{\sigma}_{ab}(Z)\,\mathrm{d}Z
=\delta_{ma}\delta_{nb},
\qquad \sigma=\downarrow,\uparrow,
\label{eq:norm_Z}
\end{equation}
for ordered pairs \(m<n\) and \(a<b\), where \(Z\) denotes the spatial coordinates.

We now evaluate the OBDMs from Eq.~\eqref{eq:sm-excited-m2-wavefunction}. Writing \(C_{mn}=(-1)^{m+n+3}W_{mn}\) and substituting into the OBDM definition, the spin-down component becomes
\begin{align}
\rho^{(2)}_{\downarrow,ex}(x,y)
&=\frac{2}{Z_{2}}\sum_{m<n}\sum_{a<b}C^{*}_{mn}C_{ab}
\int_{[0,L]^{N-2}}\!\mathrm{d}Z\,
\big[D^{\uparrow}_{mn}(Z)\big]^{*}D^{\uparrow}_{ab}(Z)
\nonumber\\
&\quad\times\int^{L}_{0}\mathrm{d}z\,D^{\downarrow*}_{mn}(x,z)D^{\downarrow}_{ab}(y,z)\\
&=\frac{1}{Z_{2}}\sum_{m<n}\left|W_{mn}\right|^{2}
\left[\phi^{*}_{m}(x)\phi_{m}(y)+\phi^{*}_{n}(x)\phi_{n}(y)\right],
\end{align}
in which we have used the condition~\eqref{eq:norm_Z}.
Expanding the remaining two-particle spin-down determinant and using the orthogonality of the single-particle orbitals then yields the second line. Here and below, $\phi_{j}=\phi_{k_{j}}$.

For the spin-up component, integration over both spin-down coordinates removes the cross terms in the same way, and the OBDM of each remaining normalized spin-up determinant is the sum of the projectors onto its \(N-2\) occupied orbitals. Explicitly,
\begin{align}
\rho^{(2)}_{\uparrow,ex}(x,y)
&=\frac{1}{Z_{2}}\sum_{m<n}\left|W_{mn}\right|^{2}(N-2)
\int_{[0,L]^{N-3}}\mathrm{d}Z\,
D^{\uparrow*}_{mn}(x,Z)D^{\uparrow}_{mn}(y,Z)\\
&=\frac{1}{Z_{2}}\sum_{m<n}\left|W_{mn}\right|^{2}
\sum_{j\notin\{m,n\}}\phi^{*}_{j}(x)\phi_{j}(y).
\end{align}
Here we have used the symmetry \(W_{mn}=W_{nm}\), which follows directly from the definition of \(W_{mn}\) in Eq.~\eqref{eq:sm-excited-m2-weight}. Consequently, for fixed \(j\), the sum over configurations containing \(j\) can be written unambiguously as \(\sum_{l\neq j}|W_{jl}|^{2}\). Collecting the coefficient of each orbital in the two equations above gives the occupation weights
\begin{equation}
Q_{j}=\frac{\sum_{l\neq j}|W_{jl}|^{2}}{Z_{2}},
\qquad
P_{j}=\frac{\sum_{m<n,\,j\notin\{m,n\}}\left|W_{mn}\right|^{2}}{Z_{2}}
=1-Q_{j}.
\label{eq:sm-excited-m2-weights}
\end{equation}
The spin-resolved OBDMs are therefore
\begin{equation}
\rho^{(2)}_{\downarrow,ex}(r)=\frac{1}{L}\sum^{N}_{j=1}Q_{j}\mathrm{e}^{\mathrm{i}k_{j}r},\quad
\rho^{(2)}_{\uparrow,ex}(r)=\frac{1}{L}\sum^{N}_{j=1}P_{j}\mathrm{e}^{\mathrm{i}k_{j}r}.
\label{eq:sm-excited-m2-obdm-orbitals}
\end{equation}

To obtain the momentum distribution, we insert the spin-down OBDM into Eq.~\eqref{eq:sm-momentum-definition}:
\begin{equation}
n^{(2)}_{\downarrow,ex}(k)=\sum_{j}Q_{j}\int^{L}_{0}\mathrm{d}x\,\phi_{k}(x)\phi^{*}_{j}(x)\int^{L}_{0}\mathrm{d}y\,\phi^{*}_{k}(y)\phi_{j}(y)=\sum_{j}Q_{j}\delta_{k,k_{j}}.
\end{equation}
The same calculation with $P_{j}$ gives the spin-up momentum distribution. Thus, on the distinct charge orbitals,
\begin{equation}
n^{(2)}_{\downarrow,ex}(k_{j})=Q_{j},\quad n^{(2)}_{\uparrow,ex}(k_{j})=P_{j},\quad n^{(2)}_{ex}(k_{j})=1.
\label{eq:sm-excited-m2-momentum}
\end{equation}
All three distributions vanish outside the limiting charge set, and the particle numbers follow from $\sum_{j}Q_{j}=2$ and $\sum_{j}P_{j}=N-2$.

\section{Adiabatically Evolved States around $c=0$: $M=3$ and Arbitrary $M$}
\label{sec:sm-excited-general}

This section extends the evolved-state analysis of Sec.~\ref{sec:sm-excited-m2} from $M=2$ to $M=3$ and arbitrary $M$. The derivation follows the same logic: expand the limiting determinants in the noninteracting limit, identify the surviving configuration weights, and extract from the resulting wave function the spin-resolved OBDMs and momentum distributions. We close with explicit results for $M=3$ and a numerical illustration for $N=L=10$, $M=3$.

Let $A=\{a_{1}<\cdots<a_{M}\}\subset\{1,\dots,N\}$ and $\bar{A}$ be its complement. Expanding the first $M$ rows of every limiting determinant in Eq.~\eqref{eq:sm-bethe-determinants}, each selected minor contains a determinant permutation $\pi$ and a rapidity permutation $R$. For fixed $\pi$, the sum over $R$ of the denominator product is independent of $\pi$, because relabeling $R$ still spans $S_{M}$; the remaining signed sum over $\pi$ is a Slater determinant. The normalized excited-state wave function is therefore
\begin{equation}
\Psi^{(M)}_{ex}=Z_M^{-1/2}\sum_{|A|=M}(-1)^{\epsilon_{A}}W_{A}D^{\downarrow}_{A}(X)D^{\uparrow}_{\bar{A}}(Y),
\label{eq:sm-excited-general-wavefunction}
\end{equation}
where $W_A$ is the permanent of the matrix $[(k_{a_i}-\lambda_\alpha)^{-1}]$ for the spin-down orbitals in $A$,
\begin{equation}
W_{A}=\sum_{R\in S_{M}}\prod_{i=1}^{M}\frac{1}{k_{a_{i}}-\lambda_{R_{i}}},
\end{equation}
and the normalization constant is $Z_M=\sum_{|A|=M}|W_A|^2$. The Laplace expansion gives the sign $(-1)^{\epsilon_A}$ with $\epsilon_A=M(M+1)/2+\sum_{a\in A}a$, and the complementary set $\bar A$ contains the occupied spin-up orbitals.

The OBDM of each surviving determinant is a sum of its occupied orbital projectors. We obtain
\begin{equation}
\rho^{(M)}_{\downarrow,ex}(x,y)=\frac{1}{Z_{M}}\sum_{|A|=M}\left|W_{A}\right|^{2}\sum_{j\in A}\phi^{*}_{j}(x)\phi_{j}(y),
\end{equation}
\begin{equation}
\rho^{(M)}_{\uparrow,ex}(x,y)=\frac{1}{Z_{M}}\sum_{|A|=M}\left|W_{A}\right|^{2}\sum_{j\notin A}\phi^{*}_{j}(x)\phi_{j}(y).
\end{equation}
Interchanging the orbital and configuration sums gives the spin-resolved OBDMs
\begin{equation}
\rho^{(M)}_{\downarrow,ex}(r)=\frac{1}{L}\sum_{j}Q_{j}\mathrm{e}^{\mathrm{i}k_{j}r},\quad
\rho^{(M)}_{\uparrow,ex}(r)=\frac{1}{L}\sum_{j}P_{j}\mathrm{e}^{\mathrm{i}k_{j}r},
\end{equation}
where $Q_j=Z_M^{-1}\sum_{A\ni j,\,|A|=M}|W_A|^2$ and $P_j=1-Q_j$. Fourier projection as in the $M=2$ calculation then gives the momentum distributions
\begin{equation}
n^{(M)}_{\downarrow,ex}\left(k_{j}\right)=Q_{j},\quad n^{(M)}_{\uparrow,ex}\left(k_{j}\right)=P_{j}.
\end{equation}
All other momenta have zero occupation. Since each configuration contains exactly $M$ spin-down and $N-M$ spin-up orbitals, the weights satisfy $\sum_{j}Q_{j}=M$, $\sum_{j}P_{j}=N-M$, and $0\leq Q_{j},P_{j}\leq1$. The spin-summed quantities are independent of the rapidity weights:
\begin{equation}
\rho_{ex}(r)=\frac{1}{L}\sum^{N}_{j=1}\mathrm{e}^{\mathrm{i}k_{j}r},\quad n_{ex}\left(k_{j}\right)=1.
\label{eq:sm-excited-general-total}
\end{equation}

For $M=3$, we use $W_{abd}=\sum_{R\in S_{3}}[(k_{a}-\lambda_{R_{1}})(k_{b}-\lambda_{R_{2}})(k_{d}-\lambda_{R_{3}})]^{-1}$ with $a<b<d$. The six terms have the same structure as Eq.~\eqref{eq:sm-excited-m2-weight}. The normalized excited-state wave function is
\begin{equation}
\Psi^{(3)}_{ex}=Z^{-1/2}_{3}\sum_{a<b<d}(-1)^{a+b+d}W_{abd}D^{\downarrow}_{abd}D^{\uparrow}_{\overline{abd}},\quad Z_{3}=\sum_{a<b<d}|W_{abd}|^{2}.
\label{eq:sm-excited-m3-wavefunction}
\end{equation}
Summing the configuration probabilities over all triples containing orbital $j$ gives its spin-down occupation probability,
\begin{equation}
Q^{(3)}_{j}=\frac{1}{Z_{3}}\sum_{\substack{l<m\\ l,m\neq j}}\left|W_{jlm}\right|^{2},\quad P^{(3)}_{j}=1-Q^{(3)}_{j}.
\label{eq:sm-excited-m3-weights}
\end{equation}
For symmetric charge momenta $\{\pm p_{i}\}$ with no zero momentum, the rapidities $(-\lambda,0,\lambda)$ satisfy Eq.~\eqref{eq:sm-free-rapidity-equation} if
\begin{equation}
2\lambda^{2}\sum^{N/2}_{i=1}\frac{1}{\lambda^{2}-p^{2}_{i}}=3.
\label{eq:sm-excited-m3-rapidity}
\end{equation}
The weights in Eq.~\eqref{eq:sm-excited-m3-weights} then give the spin-resolved OBDMs
\begin{equation}
\rho^{(3)}_{\downarrow,ex}(r)=\frac{1}{L}\sum_{j}Q^{(3)}_{j}\mathrm{e}^{\mathrm{i}k_{j}r},\quad
\rho^{(3)}_{\uparrow,ex}(r)=\frac{1}{L}\sum_{j}\left(1-Q^{(3)}_{j}\right)\mathrm{e}^{\mathrm{i}k_{j}r},
\label{eq:sm-excited-m3-obdm-spin}
\end{equation}
and Fourier projection onto each occupied momentum $k_j$ gives the momentum distributions
\begin{equation}
n^{(3)}_{\downarrow,ex}(k_{j})=Q^{(3)}_{j},\quad n^{(3)}_{\uparrow,ex}(k_{j})=1-Q^{(3)}_{j},\quad n^{(3)}_{ex}(k_{j})=1.
\label{eq:sm-excited-m3-momentum}
\end{equation}
These occupations vanish outside the charge set, and their sums are $3$, $N-3$, and $N$, respectively.

\begin{figure}[H]
  \centering
  \includegraphics[width=0.90\linewidth]{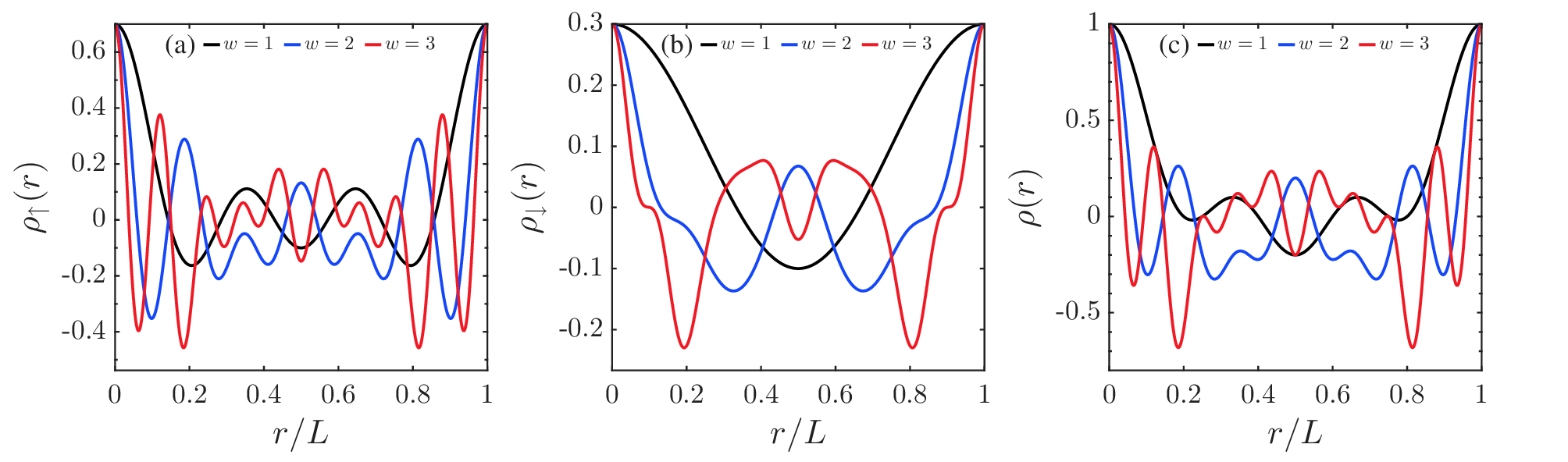}
  \caption{OBDMs at the beginning of the first three interaction cycles for $N=L=10$, $M=3$. Panels (a), (b), and (c) show the spin-up OBDM $\rho_\uparrow(r)$, the spin-down OBDM $\rho_\downarrow(r)$, and the total OBDM $\rho(r)$, respectively. Black, blue, and red curves correspond to $w=1,2,3$, respectively.}
  \label{fig:sm-spin-obdm}
\end{figure}

To illustrate these results, we examine the zero-coupling states at the beginning of the first three interaction cycles for $N=L=10$ and $M=3$. For the initial ground state ($w=1$), the spin-resolved OBDMs in Figs.~\ref{fig:sm-spin-obdm}(a) and \ref{fig:sm-spin-obdm}(b) follow Eq.~\eqref{eq:sm-ground-m3-obdm-spin}. For the adiabatically evolved states (\(w=2,3\)), we evaluate Eq.~\eqref{eq:sm-excited-m3-obdm-spin} using the nonzero spin rapidities determined by Eq.~\eqref{eq:sm-excited-m3-rapidity}. The spin densities fix the values at zero separation for all three states, with $\rho_\uparrow(0)=(N-M)/L=0.7$ and $\rho_\downarrow(0)=M/L=0.3$.

For $w=1$, the total OBDM in Fig.~\ref{fig:sm-spin-obdm}(c) follows Eq.~\eqref{eq:sm-ground-m3-obdm-total}. For $w=2,3$, the two spin weights on each occupied charge orbital sum to unity, so $\rho(r)$ depends only on the occupied momenta and is independent of the rapidity [Eq.~\eqref{eq:sm-excited-general-total}]. All three curves start at $\rho(0)=N/L=1$, but $\rho(r)$ decreases more rapidly near $r=0$ as $w$ increases.

\begin{figure}[H]
  \centering
  \includegraphics[width=0.78\linewidth]{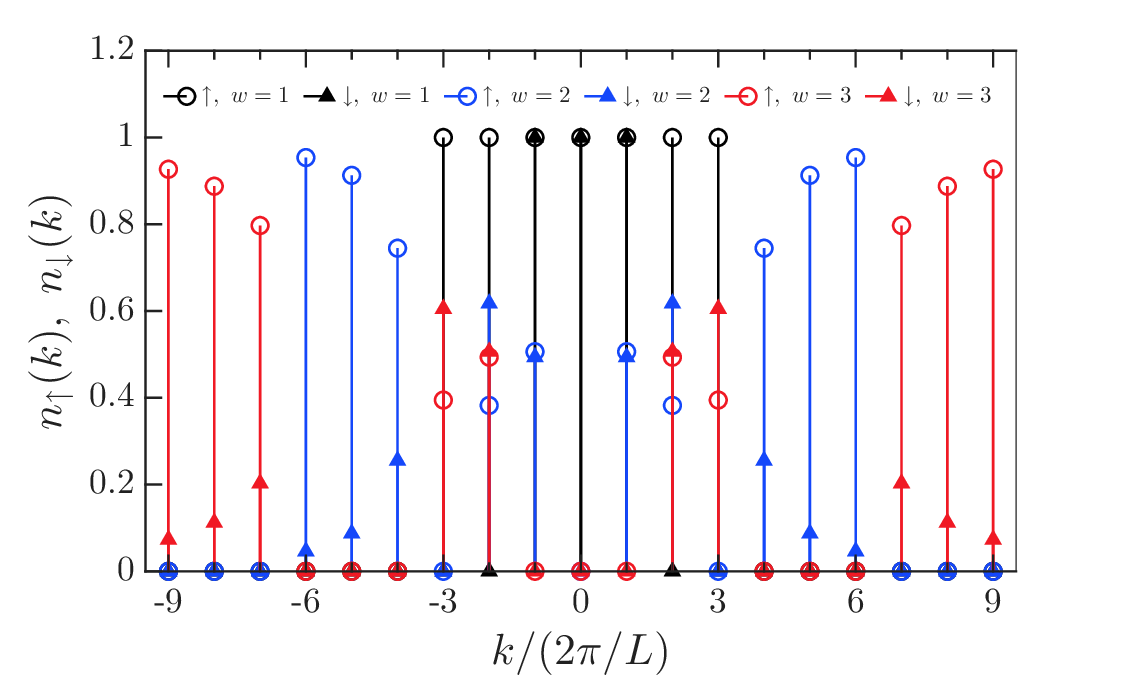}
  \caption{Spin-resolved momentum distributions at the start of the first three interaction cycles for $N=L=10$, $M=3$. Circles and triangles denote spin-up and spin-down momentum distributions, respectively. The momentum distributions for $w=1,2,3$ use the same colors as in Fig.~\ref{fig:sm-spin-obdm}.}
  \label{fig:sm-spin-momentum}
\end{figure}

The corresponding momentum distributions are the Fourier transforms of the spin-resolved OBDMs (Fig.~\ref{fig:sm-spin-momentum}). In the initial ground state, the seven spin-up fermions occupy the modes $k/(2\pi/L)=-3,\ldots,3$ and the three spin-down fermions occupy $k/(2\pi/L)=-1,0,1$, so the three central modes are doubly occupied. For $w=2,3$, each occupied mode carries complementary fractional spin occupations [Eq.~\eqref{eq:sm-excited-m3-momentum}]. The outermost occupied modes shift from $k/(2\pi/L)=\pm3$ to $\pm6$ and then to $\pm9$, accounting for the more closely spaced oscillations in Fig.~\ref{fig:sm-spin-obdm}(c).

\section{Monte Carlo Results for the OBDM and Momentum Distributions at Arbitrary Interaction Strength}
\label{sec:sm-mc}

This section presents the Monte Carlo evaluation of the spin-resolved OBDMs and momentum distributions, and discusses their evolution over the first two interaction cycles.

In the ordered sector $x_1<\cdots<x_N$ considered in Eq.~\eqref{eq:sm-nested}, the spin-down particles occupy the first $M$ positions. For an arbitrary configuration $(X,Y)$, let $Q$ order the coordinates as $x_{Q_1}<\cdots<x_{Q_N}$, and let $y_1<\cdots<y_M$ denote the positions of the spin-down particles in this sequence. With the overall coordinate-independent factor set to unity, the unnormalized coordinate Bethe wave function is
\begin{equation}
\Phi(X;Y)=\sgn(Q)
\sum_{P\in S_N}\sgn(P)
\sum_{R\in S_M}A(R)
\prod_{a=1}^{M}F_P(y_a,\lambda_{R_a})
\exp\!\left(\mathrm{i}\sum_{j=1}^{N}k_{P_j}x_{Q_j}\right),
\label{eq:sm-bethe-wavefunction}
\end{equation}
where $A(R)$ and $F_P$ are given by Eqs.~\eqref{eq:sm-spin-amplitude} and~\eqref{eq:sm-nested-spin-factor}, respectively. The factor $\sgn(Q)$ follows from fermionic antisymmetry under permutations of the particle labels. When $Q$ is the identity, $y_a=a$, and Eq.~\eqref{eq:sm-bethe-wavefunction} reduces to the permutation sum in Eq.~\eqref{eq:sm-nested}.

To track one-body correlations between successive cycle starts, we compute the spin-resolved OBDMs by Monte Carlo integration~\cite{Chang2023sm}. For each spin component $\sigma$, we select one particle of that spin, label it as particle~1, and write the wave function in this labeling as $\Phi_\sigma$. The spin-resolved OBDM is
\begin{equation}
\rho_\sigma(x,y)
=\frac{N_\sigma}{\mathcal{N}}
\int_{[0,L]^{N-1}}\!\mathrm{d}x_2\cdots \mathrm{d}x_N\,
\Phi_\sigma^*(x,x_2,\ldots,x_N)
\Phi_\sigma(y,x_2,\ldots,x_N),
\label{eq:sm-mc-obdm}
\end{equation}
where $\mathcal{N}=\int \mathrm{d}X\,\mathrm{d}Y\,|\Phi(X;Y)|^2$ is the squared norm of the wave function in Eq.~\eqref{eq:sm-bethe-wavefunction}. By translational invariance, $\rho_\sigma(x,y)$ depends only on the separation $r=y-x$.

\begin{figure}[H]
  \centering
  \includegraphics[width=\linewidth]{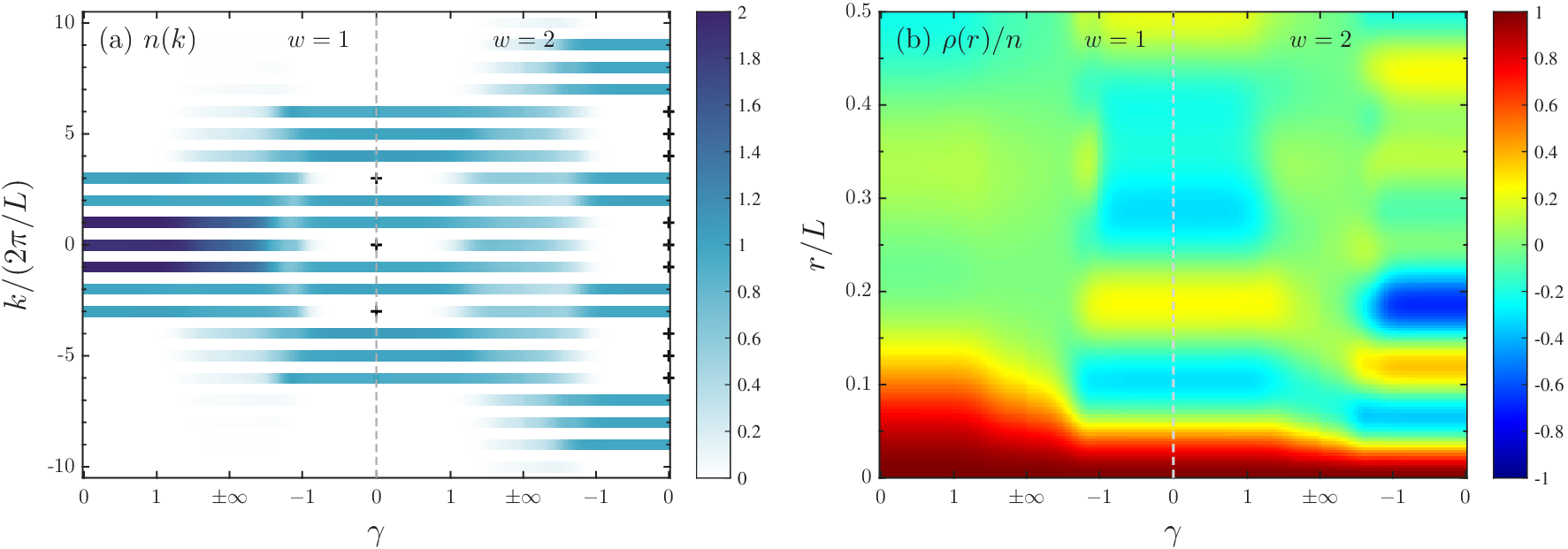}
  \caption{(a) Total momentum distribution $n(k)$ and (b) normalized total OBDM $\rho(r)/n$ during the first two interaction cycles for $N=L=10$, $M=3$. Black crosses ($+$) mark inner-region holes at $\gamma=0$. The OBDM is plotted for $0\leq r/L\leq0.5$, with values for $0.5<r/L\leq1$ inferred from symmetry about $r/L=0.5$.}
  \label{fig:sm-loop}
\end{figure}

For each spin component, we generate 2048 configurations by sampling the coordinates of the remaining $N-1$ particles independently and uniformly on the ring. For each configuration, we hold these coordinates fixed and evaluate the wave function at 320 equally spaced positions of the selected particle. Averaging the wave-function product in Eq.~\eqref{eq:sm-mc-obdm} over the sampled configurations yields an estimate of $\rho_\sigma(r)$. We then Fourier transform $\rho_\sigma(r)$ according to Eq.~\eqref{eq:sm-momentum-definition} to obtain the momentum distribution $n_\sigma(k)$. Summing over the two spin components gives the total OBDM $\rho(r)$ and the total momentum distribution $n(k)$. Here $n=N/L$ is the total density. Over the range shown in Fig.~\ref{fig:sm-loop}, the largest pointwise standard error of $\rho(r)/n$ is approximately $0.046$.

During the first two interaction cycles, the momentum distribution broadens as particles occupy states of progressively larger $|k|$ [Fig.~\ref{fig:sm-loop}(a)]. In the strong-coupling limit, the distribution develops an extended power-law tail~\cite{Barth2011sm}. At the start of the second cycle, there is one hole at each of the momenta $k/(2\pi/L)=0,\pm3$; by the start of the third cycle, the holes form three groups of three consecutive holes each.

Figure~\ref{fig:sm-loop}(b) shows the smooth evolution of the total OBDM across the adiabatic interaction cycles. At weak coupling, the Friedel oscillations are pronounced and closely spaced; at strong coupling, they weaken with increasing cycle number.


\begin{thebibliography}{99}
\bibitem{Bloch2008} I. Bloch, J. Dalibard, and W. Zwerger, Rev. Mod. Phys. \textbf{80}, 885 (2008).
\bibitem{Olshanii1998} M. Olshanii, Phys. Rev. Lett. \textbf{81}, 938 (1998).
\bibitem{Inouye1998} S. Inouye, M. R. Andrews, J. Stenger, H.-J. Miesner, D. M. Stamper-Kurn, and W. Ketterle, Nature \textbf{392}, 151 (1998).
\bibitem{Chin2010} C. Chin, R. Grimm, P. Julienne, and E. Tiesinga, Rev. Mod. Phys. \textbf{82}, 1225 (2010).
\bibitem{Rigol2007} M. Rigol, V. Dunjko, and M. Olshanii, Nature \textbf{452}, 854 (2008).
\bibitem{Langen2015} T. Langen, S. Erne, R. Geiger, B. Rauer, T. Schweigler, M. Kuhnert, W. Rohringer, I. E. Mazets, T. Gasenzer, and J. Schmiedmayer, Science \textbf{348}, 207 (2015).
\bibitem{Vidmar2016} L. Vidmar and M. Rigol, J. Stat. Mech. \textbf{2016}, 064007.
\bibitem{Gamayun2020} O. Gamayun, O. Lychkovskiy, and M. B. Zvonarev, SciPost Phys. \textbf{8}, 053 (2020).
\bibitem{Bastianello2026} A. Bastianello, Y. Zeng, S. Dhar, Z. Wang, X. Yu, M. Horvath, G. E. Astrakharchik, Y. Guo, H. C. N\"agerl, and M. Landini, Phys. Rev. Lett. \textbf{136}, 230402 (2026).
\bibitem{Zeng2026} Y. Zeng, A. Bastianello, S. Dhar, Z. Wang, X. Yu, M. Horvath, G. E. Astrakharchik, Y. Guo, H. C. N\"agerl, and M. Landini, arXiv:2602.17657.
\bibitem{Kinoshita2004} T. Kinoshita, T. Wenger, and D. S. Weiss, Science \textbf{305}, 1125 (2004).
\bibitem{Haller2009} E. Haller, M. Gustavsson, M. J. Mark, J. G. Danzl, R. Hart, G. Pupillo, and H. C. N\"agerl, Science \textbf{325}, 1224 (2009).
\bibitem{Chen2010} S. Chen, X.-W. Guan, X. Yin, L. Guan, and M. T. Batchelor, Phys. Rev. A \textbf{81}, 031608(R) (2010).
\bibitem{Senaratne2022} R. Senaratne, D. Cavazos-Cavazos, S. Wang, F. He, Y.-T. Chang, A. Kafle, H. Pu, X.-W. Guan, and R. G. Hulet, Science \textbf{376}, 1305 (2022).
\bibitem{Yang1967} C. N. Yang, Phys. Rev. Lett. \textbf{19}, 1312 (1967).
\bibitem{Gaudin1967} M. Gaudin, Phys. Lett. A \textbf{24}, 55 (1967).
\bibitem{Takahashi2005} M. Takahashi, \textit{Thermodynamics of One-Dimensional Solvable Models} (Cambridge University Press, Cambridge, 2005).
\bibitem{Guan2013} X.-W. Guan, M. T. Batchelor, and C. Lee, Rev. Mod. Phys. \textbf{85}, 1633 (2013).
\bibitem{Guan2022} J.  Pan, J.  Luo, and X.-W. Guan, Commun. Theor. Phys. \textbf{74}, 125802 (2022).
\bibitem{Yin2024} X. Yin, H. Yu, Y.  Hao, and Y.  Zhang, Acta Phys. Sin. \textbf{73}, 020302 (2024) (in Chinese).
\bibitem{Yin2026b} X.  Yin and Y.  Su, Acta Phys. Sin. \textbf{75}, 200317 (2026) (in Chinese).
\bibitem{Bertini2016} B. Bertini, M. Collura, J. De Nardis, and M. Fagotti, Phys. Rev. Lett. \textbf{117}, 207201 (2016).
\bibitem{CastroAlvaredo2016} O. A. Castro-Alvaredo, B. Doyon, and T. Yoshimura, Phys. Rev. X \textbf{6}, 041065 (2016).
\bibitem{DeNardis2018} J. De Nardis, D. Bernard, and B. Doyon, Phys. Rev. Lett. \textbf{121}, 160603 (2018).
\bibitem{Doyon2020} B. Doyon, SciPost Phys. Lect. Notes \textbf{18} (2020).
\bibitem{Scopa2021} S. Scopa, P. Calabrese, and L. Piroli, Phys. Rev. B \textbf{104}, 115423 (2021).
\bibitem{Scopa2022} S. Scopa, P. Calabrese, and L. Piroli, Phys. Rev. B \textbf{106}, 134314 (2022).
\bibitem{Yin2026} X. Yin, D. Niu, S. Zhang, S. Zhang, Y. Zhang, and X.-W. Guan, Chin. Phys. Lett. \textbf{43}, 120706 (2026).
\bibitem{Liu2026} Z. Liu, X. Yin, Y. Zhang, S.  Zhang, and X.-W. Guan, Phys. Rev. B \textbf{114}, 285117 (2026).
\bibitem{Kinoshita2006} T. Kinoshita, T. Wenger, and D. S. Weiss, Nature \textbf{440}, 900 (2006).
\bibitem{SM} See Supplemental Material for detailed derivations of the ground state and adiabatically evolved states at $c=0$, as well as the Monte Carlo procedure for arbitrary interaction strengths.
\bibitem{Weiss2020} J. M. Wilson, N. Malvania, Y. Le, Y. Zhang, M. Rigol, and D. S. Weiss, Science \textbf{367}, 1461 (2020).
\bibitem{LiuGuan2026} Z. Liu  and X.-W. Guan, Fractional Exclusion Statistics in Quantum Holonomy  (2026).
\end{thebibliography}

\begin{thebibliography}{8}
\bibitem{Takahashi1971sm} M. Takahashi, Prog. Theor. Phys. \textbf{46}, 1388 (1971).
\bibitem{Gaudin1967sm} M. Gaudin, Phys. Lett. A \textbf{24}, 55 (1967).
\bibitem{Yang1967sm} C. N. Yang, Phys. Rev. Lett. \textbf{19}, 1312 (1967).
\bibitem{Oelkers2006sm} N. Oelkers, M. T. Batchelor, M. Bortz, and X.-W. Guan, J. Phys. A: Math. Gen. \textbf{39}, 1073 (2006).
\bibitem{Chang2023sm} M. Chang, X. Yin, L. Chen, and Y. Zhang, Phys. Rev. A \textbf{107}, 053312 (2023).
\bibitem{Barth2011sm} M. Barth and W. Zwerger, Ann. Phys. \textbf{326}, 2544 (2011).
\end{thebibliography}
\end{document}